\documentclass[aps, prx, reprint, amsmath, amssymb,floatfix,nofootinbib, superscriptaddress]{revtex4-2}

\usepackage[dvipsnames,svgnames,x11names]{xcolor}
\usepackage[english]{babel} 
\usepackage{hyperref}
\usepackage{natbib}
\hypersetup{
    colorlinks = true,
    linkcolor  = ForestGreen, 
    citecolor  = Crimson,   
    urlcolor   = Crimson,      
    anchorcolor= Black         
}
\usepackage{cleveref}
\usepackage{physics}
\usepackage{graphicx}
\usepackage{bm}
\usepackage{booktabs}
\usepackage{float}
\usepackage[bordercolor=teal, backgroundcolor=white]{todonotes}

\newcommand{\be}{\begin{equation}}
\newcommand{\ee}{\end{equation}}
\newcommand{\ba}{\begin{eqnarray}}
\newcommand{\ea}{\end{eqnarray}}

\setuptodonotes{inline}

\begin{document}

\title{Performant Generative AI with Quantum Priors}
\author{Ian Lu}
\email{ilu@dwavesys.com}
\affiliation{D-Wave Quantum, 3033 Beta Ave., Burnaby, BC V5G 4M9, Canada
}
\affiliation{University of Toronto, Toronto, ON M5S 2E4, Canada}
\author{J. Quetzalcóatl Toledo-Marín}
\affiliation{D-Wave Quantum, 3033 Beta Ave., Burnaby, BC V5G 4M9, Canada
}%
\author{Vladimir Vargas-Calderón}
\affiliation{D-Wave Quantum, 3033 Beta Ave., Burnaby, BC V5G 4M9, Canada
}%
\author{Anahita Mansouri Bigvand}
\affiliation{D-Wave Quantum, 3033 Beta Ave., Burnaby, BC V5G 4M9, Canada
}%
\author{Jack Raymond}
\affiliation{D-Wave Quantum, 3033 Beta Ave., Burnaby, BC V5G 4M9, Canada
}%
\author{Mohsen Rahmani}
\affiliation{D-Wave Quantum, 3033 Beta Ave., Burnaby, BC V5G 4M9, Canada
}%
\author{Mahdieh Malekian}
\affiliation{D-Wave Quantum, 3033 Beta Ave., Burnaby, BC V5G 4M9, Canada
}%
\author{Pau Farré}
\affiliation{D-Wave Quantum, 3033 Beta Ave., Burnaby, BC V5G 4M9, Canada
}%
\author{Steve Sidhu}
\affiliation{D-Wave Quantum, 3033 Beta Ave., Burnaby, BC V5G 4M9, Canada
}%
\author{Geoffrey Fox}
\affiliation{University of Virginia, Charlottesville, VA, USA
}%
\author{Karsten Kreis}
\affiliation{NVIDIA
}%
\author{Rishit Sheth}
\affiliation{D-Wave Quantum, 3033 Beta Ave., Burnaby, BC V5G 4M9, Canada
}%
\author{Firas Hamze}
\affiliation{D-Wave Quantum, 3033 Beta Ave., Burnaby, BC V5G 4M9, Canada
}%
\author{Kevin Chern}
\affiliation{D-Wave Quantum, 3033 Beta Ave., Burnaby, BC V5G 4M9, Canada
}%
\author{Mohammad Amin}
\email{amin@dwavesys.com}
\affiliation{D-Wave Quantum, 3033 Beta Ave., Burnaby, BC V5G 4M9, Canada
}
\affiliation{Department of Physics, Simon Fraser University, Burnaby, BC V5A 1S6, Canada
}
\date{\today}

\begin{abstract}

Quantum systems can represent complex, multimodal probability distributions, making them promising candidates for use as priors in generative models.
Among current quantum computing platforms, quantum annealing processors are particularly attractive for their large scale and demonstrated access to spin-glass distributions that are hard to reproduce classically \cite{king2025beyondclassical}.
Here we use these distributions as a generative resource within an image autoencoder and demonstrate competitive performance.
The priors are prepared over a wide range of annealing times on a 4096-qubit subgraph of an Advantage2\texttrademark~quantum annealer. Incorporating such a large-scale, non-Boltzmann prior into an advanced generative framework required several technical innovations, including Hamiltonian-informed bridges, distribution matching across mixed continuous and discrete spaces, and a projected discriminator. Our model achieves considerably lower Fréchet Inception Distance (FID) than a Bernoulli-prior baseline and is competitive with the state-of-the-art across multiple image datasets.
For the studied priors, performance is best at annealing times where coherent evolution dominates the generation of critical correlations, 
so the quantum prior behaves more like a Born machine than a Boltzmann machine.  
To explain this, we introduce the correlation capacity, a spectral measure of the structure and effective dimensionality of the correlations available for encoding information, and show that it captures the observed behavior of FID vs annealing time.

\end{abstract}

\maketitle

\begin{figure*}[!t]
\centering
\includegraphics[width=\textwidth]{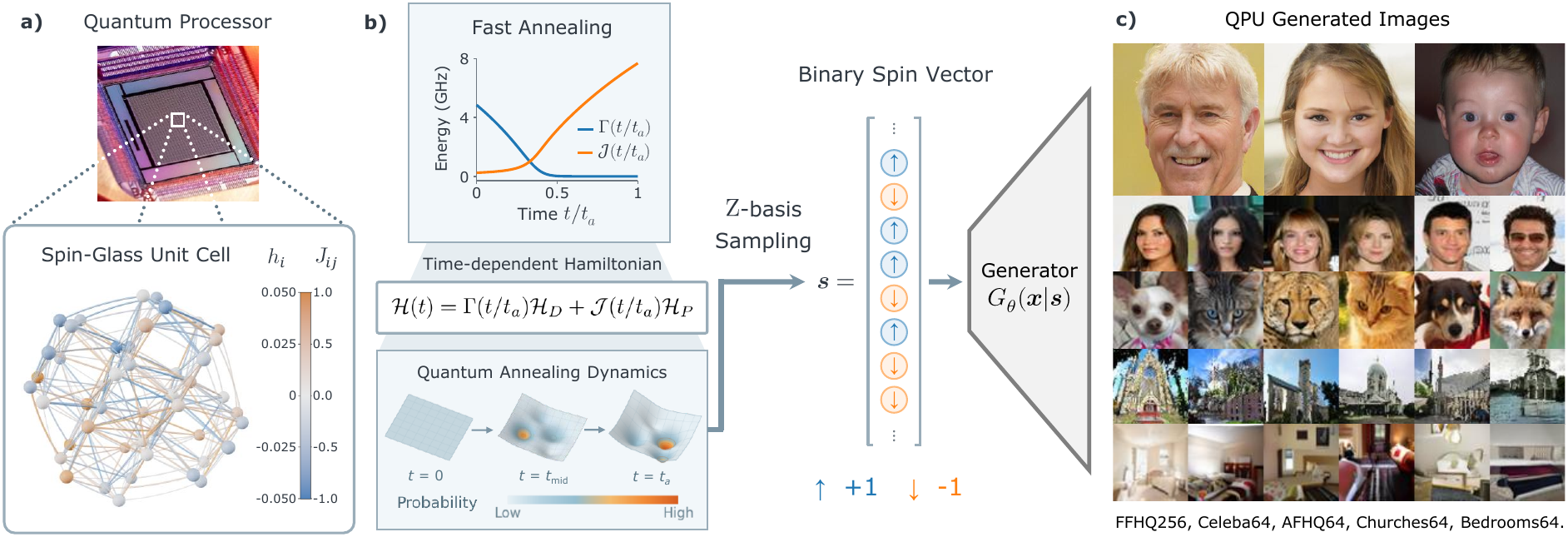}
\caption{
\textbf{Image generation with a quantum spin-glass prior.}
\textbf{(a)} The QPU prior uses 4096 qubits and 35,501 couplers on a working subgraph of an Advantage2 quantum annealer, shown with an illustrative $Z_1$ unit cell of Zephyr topology (48 qubits, 280 couplers). Node and edge colors encode the effective fields $h_i$ and couplings $J_{ij}$.
\textbf{(b)} Fast annealing under the transverse-field Ising Hamiltonian, with schedules $\Gamma(t/t_a)$ and $\mathcal{J}(t/t_a)$ controlling the driver $\mathcal{H}_D$ and problem Hamiltonian $\mathcal{H}_P$. Schematic energy landscapes at $t=0$, $t_{\mathrm{mid}}$, and $t_a$ show scaled Ising energy (height) and $Z$-basis probability (color). Measurement yields binary spin vectors $\bm{s}\in\{-1,+1\}^{N}$ from the QPU distribution, which serve as the generative prior and are passed through the classical generator $G_\theta(\bm{x}|\bm{s})$ to produce images.
\textbf{(c)} QPU-generated images for Flickr-Faces-HQ (FFHQ) ($256\times256$) and CelebA, Animal-Faces-HQ (AFHQ), LSUN Churches, and LSUN Bedrooms ($64\times64$), from top to bottom.
}
\label{fig:ffhqmain}
\end{figure*}

\section{Introduction}

Recent developments in quantum processing units (QPUs) have enabled the generation of probability distributions that are beyond the reach of known classical methods~\cite{king2025beyondclassical,Arute2019, Morvan2024}. Quantum annealing processors, as a leading example, have demonstrated a scaling advantage over classical approaches in sampling low-energy configurations~\cite{king2023quantumcritical,king2021scalingadvantage}, and have simulated the nonequilibrium dynamics of large, frustrated spin glasses intractable to state-of-the-art classical methods~\cite{king2025beyondclassical}. However, these results have primarily been demonstrations of \emph{physics}, in which the quantum device itself is the object of study. A natural question is whether the complex distributions generated by such devices can instead be harnessed as a \emph{resource}, providing utility for tasks of practical relevance beyond quantum physics. 

Generative modeling is an especially important testbed. Modern generative AI increasingly relies on latent representations whose statistics must be captured by an expressive prior~\cite{van2017neural,esser2021vqgan,ramesh2021dalle,wang2023binarylatentdiffusion}. 
Since measuring a quantum state yields samples from a complex distribution, a growing body of work has explored using quantum priors for generative models, with demonstrations in image generation~\cite{vinci2020path,rudolph2022generation,Zhou2023Hybrid,Kao2023Exploring,Chang2024LaStQGAN,Silver2023MosaiQ,kim2026multimodequantumannealinggenerative,He2025QDnCNN}, genomics \cite{Gircha2023Hybrid, jahin2025quantumclassicalhybridmolecularautoencoder, Vakili2025KRASQuantum, kunugi2026molecular},  and high-energy physics~\cite{toledo2025conditioned, fedorko2025quantum}.
Yet two limitations have persisted. First, most quantum priors have been small. 
Gate-based quantum circuits as Born-machine generators, quantum GANs, or quantum priors, all fall under this first limitation \cite{rudolph2022generation,Zhou2023Hybrid,Silver2023MosaiQ,Chang2024LaStQGAN,Kao2023Exploring}.
Second, even in the large-scale regime where only quantum annealers are available, they have been treated almost exclusively as approximate Boltzmann samplers~\cite{khoshaman2018quantum,vinci2020path,amin2018qbm,pelofske2025boltzmannsamplingfrustratedj1,boltzmann2026gilhan}, and generative quality remains far below that of the best classical models~\cite{chen2025comprehensive,zhang2024texttoimagediffusionmodelsgenerative}.

Recent hardware advances can change this picture. Annealing times as short as a few nanoseconds now give access to coherent, non-equilibrium Born distributions~\cite{King_2022, king2023quantumcritical,king2025beyondclassical}. Unlike a Boltzmann distribution, such distributions have no closed-form parametrization by the programmed couplings and local fields. This breaks the machinery on which standard latent-variable models rely. For example in a variational autoencoder setting, whether classical or quantum, the evidence lower bound and its Kullback--Leibler regularizer require an evaluable prior~\cite{kingma2013vae,amin2018qbm,khoshaman2018quantum}.
As a result, fast-annealed quantum states have so far been out of reach as generative priors.

In this work, we demonstrate the use of fast-annealed quantum priors and show that they can yield competitive performance. We use a 4096-qubit, 35,501-coupler subgraph of an Advantage2 quantum processor, with anneal times from 5\,ns to 200\,\textmu s (Fig.~\ref{fig:ffhqmain}) as a family of priors with fixed spin glass couplings for image modeling with autoencoders.
Three ingredients make this possible. (i)~Because the prior can be sampled but not evaluated, we match its distribution using maximum mean discrepancy (MMD) rather than explicitly training it.
(ii)~We introduce \emph{Hamiltonian informed bridges}, a general class of transformations for energy-based priors. They map discrete QPU samples into a continuous decoder input space using the programmed Ising energy landscape (a fixed local single-spin-flip response plus a trainable global map on the coupling eigenmodes). (iii)~We add a projected discriminator~\cite{sauer2021projectedgansconvergefaster} that supplies image-space feedback on the decoded QPU samples, capturing higher-order correlations that latent-space kernels miss in complex quantum distributions~\cite{Rudolph_2024}.

The resulting model generates images directly from QPU samples with a single decoder pass. It achieves state-of-the-art competitive FID among generative autoencoders on Flickr-Faces-HQ (FFHQ) at $256\times256$ and on CelebA, LSUN Bedrooms, LSUN Churches, and Animal-Faces-HQ (AFHQ) at $64\times64$.
In the cases we tested, our model is on par with or better than substantially more expensive iterative diffusion and energy-based models. Generation quality also depends on quantum correlations, which we quantify through a new metric, the correlation capacity. For the spin-glass Hamiltonians studied here, FID is best at annealing times of approximately 50\,ns, where correlation capacity peaks and the dynamics remain largely coherent.

Our results establish a framework for exploiting nonequilibrium quantum dynamics as a computational resource for generative AI, opening the possibility of harnessing quantum distributions that are both difficult to simulate classically and useful for machine learning. As quantum processors continue to grow in scale, connectivity, and coherence, this approach offers a promising pathway toward practical quantum advantage in generative modeling.

\section{Quantum Prior}
\label{Sec:QuantumPrior}

\subsection{Quantum annealing processor}

As the prior for our generative AI model, we use the Advantage2 superconducting quantum annealing processor, whose dynamics are governed by a time-dependent transverse-field Ising Hamiltonian
\begin{gather} 
    \mathcal{H}(t) = \Gamma(t/t_a) \mathcal{H}_D + \mathcal{J}(t/t_a)\mathcal{H}_P,
    \label{eq:Hamiltonian} \\
    \mathcal{H}_D = -\sum_{i} \sigma^x_i, \quad \mathcal{H}_P = \sum_{i} h_i \sigma^z_i + \sum_{\langle ij\rangle} J_{ij}\sigma^z_i\sigma_j^z. \label{eq:problemHamiltonian}
\end{gather}
Here, $\sigma_i^{x,z}$ denote the Pauli matrices acting on the $i$-th qubit, $\mathcal{H}_D$ is the driving Hamiltonian whose ground state serves as the initial state of the evolution, $\mathcal{H}_P$ is the programmable problem Hamiltonian, and summing over $\langle i j \rangle$ denotes summing over coupled qubits. The envelope functions $\Gamma$ and $\mathcal{J}$ control the transverse-field strength and the energy scale of the problem Hamiltonian, respectively. These functions vary monotonically throughout the anneal, transitioning from $\Gamma(0) \gg \mathcal{J}(0)$ initially to $\Gamma(1) \ll \mathcal{J}(1)$ at the end of the evolution (Fig.~\ref{fig:ffhqmain}), $t=t_a$, where $t_a$ denotes the total annealing time. The QPU is measured in the computational basis where $\sigma_i^z\ket{s} = s_i\ket{s}$ for $s_i \in \{-1, +1\}$. The classical energy, described by the problem Hamiltonian ${\cal H}_P$, corresponding to the measured state  ${\bf s} = \{s_1 , \dots , s_N\}$, is therefore
\begin{equation}
\label{eq:EP}
E_P({\bf s}) = \sum_{i}  h_i s_i + \frac{1}{2}\sum_{i,j} J_{ij}s_is_j.
\end{equation}
Here, the coupling matrix is taken to be symmetric,  ${\bf J}= {\bf J}^{\top}$, with no diagonal elements.

\subsection{Quantum critical dynamics}

When $J_{ij}$ are chosen randomly, the transverse-field Ising Hamiltonian of Eq.~\eqref{eq:Hamiltonian} undergoes a quantum spin-glass phase transition at some value of $t/t_a$. Quenching through this quantum phase transition generates long-range correlations whose correlation length depends on $t_a$ according to Kibble--Zurek scaling, as demonstrated experimentally for 3D spin glasses in Ref.~\citep{king2023quantumcritical}. That work also reported experimental evidence of a scaling advantage over classical Monte Carlo algorithms in reaching such correlated low-energy states, with the observed scaling consistent with predictions from the theory of quantum critical phenomena. Later, Ref.~\citep{king2025beyondclassical} showed, for several graph families, that classically reproducing the coherent critical dynamics of these spin-glass instances to within the QPU’s accuracy is exceptionally challenging. Our goal in this work is to harness these critical correlations as a computational resource for generative modeling.

To connect our work with these earlier studies, we use spin-glass couplings similar to those of Ref.~\citep{king2025beyondclassical}. We draw the couplings uniformly from 256 nonzero values, $J_{ij} \in \{\pm \frac{1}{128}, \pm \frac{2}{128}, \ldots, \pm 1\}$, and implement them directly on the QPU’s native Zephyr topology to exploit its high qubit connectivity. To break the global spin-flip symmetry, we additionally apply weak random longitudinal fields, $h_i \sim \mathrm{Uniform}[-0.05, 0.05]$. These fields suppress sensitivity to low-frequency ($1/f$) noise associated with symmetry-related states. And by lifting the degeneracy between configurations related by global spin reversal, they allow the model to represent a richer class of probability distributions. Because these Hamiltonians are similar to those studied before, we expect that classically reproducing the quantum distributions generated by our prior is extremely challenging. This does not mean that a competing classical model needs to reproduce these distributions, nor is it our intention to claim a quantum advantage in this work. Instead, our goal is to show that complex quantum correlations can be used in a generative model and can enhance its performance.

\subsection{Spectral entropy and correlation capacity}

Since quantum critical correlations are central to our investigation, we need a way to quantify them that is directly useful for generative modeling. 
Here, we focus on correlations between fluctuations, that is, how different variables vary together across samples.
Variables that are so strongly correlated that they are locked together, like clusters of spins in an ordered phase, behave as a single effective variable and reduce the entropy of the distribution. We are therefore interested in maximizing both correlations and entropy. In systems with a second-order phase transition, correlated fluctuations are largest at the critical point, where the correlation length diverges and is limited only by the system size. Because the relaxation time also diverges there (critical slowing down), generating such correlated samples at the critical point is challenging.

We therefore want a measure that rewards correlations but penalizes strongly locked ones. To this end, we analyze the eigenvalue spectrum $\{\lambda_n\}$ of the Pearson correlation matrix
\be
C_{ij} = \frac{\langle s_i s_j \rangle - \langle s_i \rangle \langle s_j \rangle}{\sqrt{\big(1-\langle s_i\rangle^2\big)\big(1-\langle s_j\rangle^2\big)}},
\ee
together with its associated Rényi-$\alpha$ spectral entropy,
\be
H_\alpha(\rho) = \frac{1}{1-\alpha}\ln\sum_n \rho_n^\alpha, \qquad \rho_n = \frac{\lambda_n}{N}.
\ee
Here $N$ is the total number of qubits, and $\rho_n$ are the normalized spectral weights of ${\bf C}$, representing the fraction of total variance captured by each principal mode $n$.
Using the Rényi entropies of orders $\alpha=0$ and $\alpha=1/2$, we introduce a measure of \textit{correlation capacity} (see Appendix~\ref{app:spectralcapacity} for details.),
\be
Q_C = \frac{1}{N}\left[e^{H_0(\rho)}-e^{H_{1/2}(\rho)}\right].
\label{eq:Capacity}
\ee
Here, $e^{H_0(\rho)}$ counts the nonzero eigenmodes, while $e^{H_{1/2}(\rho)}$ measures their effective spectral participation (see Appendix~\ref{app:spectralcapacity}). Their difference therefore quantifies the reduction in effective dimensionality caused by the nonuniform distribution of variance across the available modes. 
In other words, $Q_C$ measures the number of effective correlated modes normalized by the system size. For a Bernoulli distribution, all eigenvalues are equal ($\lambda_n = 1$) so $Q_C=0$. At the opposite extreme, a fully correlated ferromagnetic distribution has a single nonzero eigenvalue and also gives $Q_C=0$. Between these limits, $Q_C$ captures nontrivial correlations spread across multiple modes, and thus the correlated structure available to the generative model.

In practice, physical distributions such as those generated by the QPU can exhibit a tail of near-zero eigenvalues that is difficult to resolve and irrelevant to the dominant modes of variation that a capacity metric should capture. We therefore impose an eigenvalue cutoff set by statistical error bars (see App.~\ref{app:spectralcapacity}), retaining only the modes that carry most of the variance and can be resolved by statistical averaging. We emphasize that $Q_C$ captures only pairwise (second-order) correlations and ignores higher-order ones, which also matter in machine learning. We use it here to explain the observed generative performance. It should not be taken as a definitive measure of interspin correlations or a predictive metric for machine learning applications.

\section{Machine learning setup}
\subsection{Model Architecture}
\begin{figure*}[t]
\centering
\includegraphics[width=\textwidth]{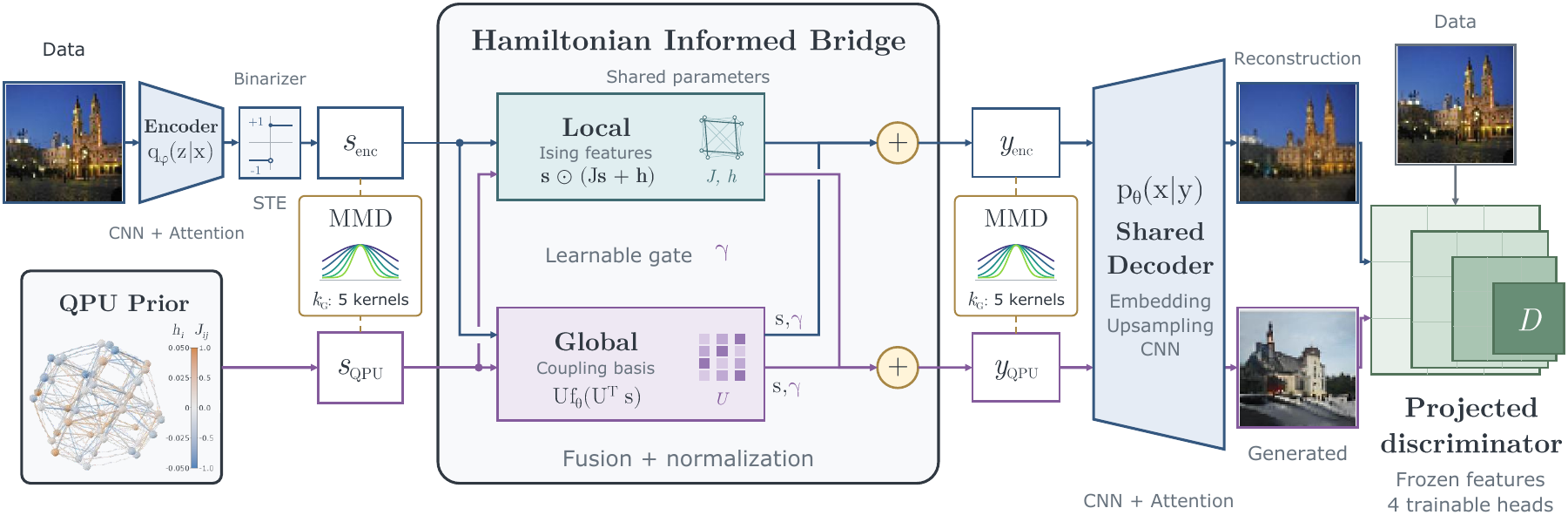}
\caption{\textbf{Hamiltonian-informed quantum generative autoencoder with a projected discriminator.}
A CNN--attention encoder $q_\phi(\bm z|\bm x)$ maps an input image $\bm x$ to
continuous latents, which are binarized into spins $\bm s_{\mathrm{enc}}$
using a sign function with a straight-through gradient estimator.
The QPU prior supplies spins $\bm s_{\mathrm{QPU}}$ from a programmed transverse-field Ising model with fields $h_i$ and couplings $J_{ij}$. Both streams pass
through the shared Hamiltonian informed bridge, combining local Ising
features and a learned global transformation. A learnable gate $\gamma$ scales the normalized global branch, including its spin skip connection $\bm s$, before addition to the local branch into decoder inputs $\bm y_{\mathrm{enc}}$ and $\bm y_{\mathrm{QPU}}$ as shown in Eq.~\eqref{eq:hamiltonianinformedbridge}. Two maximum mean discrepancy (MMD) terms, each
using five Gaussian kernels, align the encoded and prior
distributions in both raw-spin and Hamiltonian-bridged spaces. The shared
CNN--attention decoder $p_\theta(\bm x|\bm y)$ then reconstructs encoded inputs
and generates images from QPU-sampled inputs. A projected
discriminator uses frozen multiscale features and four trainable
heads to provide adversarial supervision from real, reconstructed,
and generated images. Blue and purple paths denote encoded and
QPU-sampled streams, respectively. Churches (64x64) images illustrate the data, reconstruction, and generation
pathways.}
\label{fig:QVAEarch}
\end{figure*}
Our architecture (Fig.~\ref{fig:QVAEarch}), consists of a VQGAN-style convolutional autoencoder with residual and self-attention blocks~\citep{esser2021vqgan}, encoding into a binary latent space following Ref.~\citep{wang2023binarylatentdiffusion}. To adapt this backbone to the correlated QPU prior, we replace the pointwise binary projection layer with an attention projection layer built from transformer blocks to provide additional global mixing of encoder features before binarization. For every image $\bm{x}\in\mathbb{R}^{C\times H \times W}$ in the dataset, the forward pass of the autoencoder produces a binary latent representation. We choose spin binary representations $s = \mathrm{sign}(\bm{z}) \in \{-1, +1\}^N$ for convenient Ising Hamiltonian definition, where $N$ is the dimension of the latent space. Binary latent variables are then passed through a Hamiltonian informed bridge (detailed in the following subsection) before being decoded back into the image space. Our autoencoder is deterministic, meaning that the encoder $\mathcal{E}_{\phi}$ produces a single latent representation $\bm{z}=\mathcal{E}_{\phi}(\bm{x})$ given an input $\bm{x}$, corresponding to a conditional point-mass distribution $q_{\bm{\phi}}(\bm{z} | \bm{x}) = \delta(\bm{z} - \mathcal{E}_{\bm{\phi}}(\bm{x}))$. Likewise, the decoder $\mathcal{D}_{\theta}$ follows, $p_{\bm{\theta}}(\bm{x} | \bm{z}) = \delta(\bm{x} - \mathcal{D}_{\bm{\theta}}(\bm{z}))$.

\subsection{Hamiltonian Informed Bridges}
As mentioned in the previous section, in fast, coherent annealing, QPU-generated samples carry correlations produced by the Kibble-Zurek mechanism, which arises when the system is driven rapidly through a quantum phase transition~\citep{King_2022}. The resulting samples are therefore drawn from the low-energy landscape of the problem Hamiltonian, with a distribution shaped by Kibble-Zurek statistics~\citep{king2023quantumcritical}. As the anneal is slowed, the samples concentrate even more strongly on low-energy states. Entering the thermally dominated regime does not change this picture; it only drives the distribution toward the Boltzmann distribution, which is itself concentrated on the low-energy landscape~\citep{searching2015amin}. Consequently, in every regime the region of solution space from which the QPU samples is far smaller than the full space, which a uniform Bernoulli distribution would cover. It is therefore advantageous to construct an embedding of the spin states that is informed by the low-energy landscape of the problem Hamiltonian. 

The classical energy $E_P(\mathbf{s})$ in Eq.~\eqref{eq:EP} couples the variables $s_i$ through the coupling matrix $\mathbf{J}$. When the longitudinal field $\mathbf{h} = \{h_1, \dots, h_N\}$ is absent or small, the low-energy states are governed mainly by $\mathbf{J}$. We therefore focus on transformations that account for the structure of $\mathbf{J}$. There are two natural ways to decompose the interaction term into contributions that contain no explicit interaction:
\begin{equation}
    {\bf s^\top Js} = \sum_i E^L_i(\mathbf{s})
                = \sum_n E^G_n(\mathbf{s}),
\end{equation}
where
\begin{equation}
E^L_i(\mathbf{s}) = s_i \sum_j J_{ij}\, s_j, \qquad
E^G_n(\mathbf{s}) = \lambda_n \big( U_n^{\top} \mathbf{s} \big)^2
\end{equation}
are the \emph{local} and \emph{global} energies, respectively. Here $\lambda_n$ and $U_n$ are the eigenvalues and eigenvectors of the coupling matrix, $\mathbf{J} = U \Lambda U^{\top}$, where $\Lambda = \mathrm{diag}(\lambda_1, \dots, \lambda_N)$ and $U \in \mathbb{R}^{N \times N}$ is the orthogonal matrix whose columns are the eigenvectors $U_n$.
In our Hamiltonian the longitudinal field is small. The alignment of spins in low-energy states is therefore governed by the local or global energies, as discussed below. It is also possible to incorporate ${\bf h}$ explicitly into the definitions of $E^L$ and $E^G$.

The local energy $E^L_i$ encodes how neighboring qubits tend to align relative to one another in the low-energy landscape of $E_P$. Low-energy states are those in which these local energies are, in aggregate, small. In frustrated systems, not all $E^L_i$ can be minimized simultaneously, but each still indicates the preferred relative alignment of neighboring spins. However, the local energies carry no information about global alignment, where the long-range correlations generated by the Kibble--Zurek mechanism reside. This information is partially captured by the global energies $E^G_n$, which, like the local terms, are expected to be small in the low-energy landscape and cannot all be minimized simultaneously in frustrated systems.

Writing the energy in terms of local or global energy terms gives two complementary decompositions of the Hamiltonian into terms that no longer contain explicit interactions, although they remain interdependent through frustration.
Without such interdependencies, each decomposition would provide a natural, maximally independent coordinate system for encoding information, since the ground state and other low-energy states could be described fully by minimizing the terms independently. Even with frustration, they still identify the directions of high susceptibility to local and global perturbations, respectively. The two decompositions expose different structures in the energy function, and each is informative about a different aspect of the low-energy landscape. The local terms $E^L_i$ are indexed by spins and encode whether each one is currently aligned with its effective local field. They therefore provide a representation in which a spin’s relationship to its neighbors is available as a single feature rather than something that must be inferred from the raw bits. The global terms $E^G_n$ are indexed by collective modes and encode how strongly the configuration projects onto the eigenmodes of the coupling matrix. They provide a representation in which spatially extended patterns, such as those associated with Kibble-Zurek correlations, appear as single coordinates rather than as joint configurations of many distant spins. 

Since raw spin values form an energy-agnostic basis, a model working directly on ${\bf s}$ must learn the energy structure from prior samples. In the local and global coordinates, by contrast, low-energy states occupy a small, structured region of the full set of $2^N$ states. Embedding samples in these coordinates therefore places configurations from the low-energy landscape close together and separates them from the bulk of the space, so the generative model only needs to capture the structure within this smaller region. Which representation is more faithful depends on the annealing regime; fast anneals produce short correlation lengths, for which the local decomposition should perform better, whereas slower anneals produce longer correlations, for which the global representation should be more discriminative. Covering all regimes therefore requires both.

We therefore use the local and global energy decompositions as guidance for constructing a transformation that captures the low-energy structure of QPU samples. For the local terms, we include a small contribution from $\mathbf{h}$, as shown in Eq.~\eqref{eq:hamiltonianinformedbridge}. For the global terms, we use the projection $U^\top \mathbf{s}$ in place of $E^G_n$. This lets the eigenvalues $\lambda_n$ act as weights on the importance of each eigenmode: modes with small $|\lambda_n|$ have low susceptibility because they change the energy only minimally. A truncated set of the most significant eigenmodes should therefore suffice for the embedding. Collecting $M$ such eigenvectors as the columns of $\tilde U \in \mathbb{R}^{N \times M}$, we combine the two decompositions into a single transformation that defines a vector of continuous variables
\begin{equation}
\mathbf{y} \equiv T_{\mathcal{H}}(\mathbf{s}) = \mathcal{N}\big[\mathbf{s} \odot (\mathbf{J}\mathbf{s} + \mathbf{h})\big] + \gamma\, \mathcal{N}\big[\mathbf{s} + \tilde U f_{\theta}\big(\tilde U^{\top}\mathbf{s}\big)\big].
\label{eq:hamiltonianinformedbridge}
\end{equation}
Here $f_{\theta}: \mathbb{R}^M \to \mathbb{R}^M$ is a small trainable two-layer perceptron acting on the truncated eigenmode coordinates $\tilde U^{\top}\bm{s} \in \mathbb{R}^M$, and the outer $\tilde U$ maps its output back to the $N$-dimensional spin-index space. In our models, we choose $M=N$ and let $f_{\theta}$ learn the feature mixing with the full coupling eigenspace. Additionally, we include the original spin contribution as a skip connection with the global transformation. The coefficient $\gamma = \sigma(\eta) \in (0,1)$ is a bounded trainable weight ($\sigma$ is the sigmoid function and $\eta$ a learnable scalar) that scales the global branch, and $\mathcal{N}$ denotes root mean square (RMS) normalization. Each $y_i$ serves as a Hamiltonian-informed embedding of the spin $s_i$. The decoder receives these variables instead of the bare spin values. 
\subsection{Training Objectives and Curriculum}

Parameters of the autoencoder are updated with a combination of reconstruction, prior matching, and generative adversarial losses: 
\begin{align}
\begin{aligned} 
    \mathcal{L}_{\mathrm{total}} = \mathcal{L}_{\mathrm{recon}}(\bm{x}, \hat{\bm{x}}) + \lambda_{\mathrm{prior}}\mathcal{L}_{\mathrm{prior}}(q_{\phi}(\bm{s}), p_{_\mathrm{QPU}}(\bm{s})) \\[1mm] 
    + \lambda_{\mathrm{adv}}\mathcal{L}_{\mathrm{adv}}(p_{\mathrm{data}}, p_{\mathrm{gen}}), \;\;
    p_{\mathrm{gen}} = (\mathcal{D}_{\theta} \circ T_{\mathcal{H}})_{\#} p_{_\mathrm{QPU}}(\bm{s}). \label{eq:totalobjective}
\end{aligned}
\end{align}
$\lambda_{\mathrm{adv}}$ and $ \lambda_{\mathrm{prior}}$ are hyperparameters, controlling the relative strengths of each term, and the reconstruction losses $\mathcal{L}_{\mathrm{recon}}$ are a weighted sum of a standard combination of L1 pixel, LPIPS perceptual, and adversarial reconstruction losses acting on image data $\bm{x}$ and reconstructed data $\hat{\bm{x}}$ as used in the binary autoencoder from Ref.~\citep{wang2023binarylatentdiffusion}. 

The prior loss is a distribution-level objective that matches the encoded binary latent distribution $q_\phi(\bm{s})$ to the fixed QPU prior $p_{_\mathrm{QPU}}(\bm{s})$ in both the spin space and the Hamiltonian-bridged space:
\begin{equation}
\mathcal{L}_{\mathrm{prior}}
=
\sum_{\tau\in\{\mathbb{I},T_{\mathcal{H}}\}}
\lambda_\tau\,
\operatorname{MMD}_{k}^{2}
\left(\tau_{\#}q_\phi,\tau_{\#}p_{_\mathrm{QPU}}\right).
\end{equation}
Here, $\tau_{\#}P$ denotes the pushforward distribution of $P$ under the transformation $\tau$: namely, the distribution of $\tau(\bm{s})$ when $\bm{s}\sim P(\bm s)$. The identity transformation $\mathbb{I}$ gives matching in the original spin space, while $T_{\mathcal{H}}$ gives matching in the shared Hamiltonian-bridged space. We refer to their weighted combination as the double-space MMD prior matching objective. During training, both terms are estimated from minibatches of encoded and QPU-sampled spins as detailed in Appendix~\ref{app:MMD}.

In our experiments, we use a multi-scale Gaussian (RBF) kernel $k$ with five bandwidth scales~\citep{li2015generative}:
\begin{equation}
    k(\bm z, \bm{z'}) = \sum _{j=-2}^2\exp \left(-\frac{\|{\bm z - \bm{z'}}\|^2}{2^j b}\right).
    \label{eq:RBFkernel}
\end{equation} 
The bandwidths are geometrically spaced around the base bandwidth parameter $b$ that is adaptively estimated from the mean pairwise squared distance between pooled encoder and QPU prior batches ~\citep{gretton2012kernel}. 
$b$ is recomputed for each MMD evaluation and treated as constant during backpropagation. Combining various scale bandwidths captures distributional discrepancies over local and global scales and reduces the sensitivity to the choice of any particular kernel bandwidth~\citep{li2015generative}.

During training, gradients through the sign function are computed with the straight-through estimator $\tilde{\bm{s}}= \mathrm{sg}(\bm s) + \tanh{(\bm z)} - \mathrm{sg}(\tanh{(\bm z)}),$ where $\mathrm{sg}(\cdot)$ denotes the stop-gradient operation. This way, the forward pass uses the binary latent representations while gradients act on the continuous bounded activations $\tanh{(\bm{z})} \in [-1, +1]^N$ for binary $\bm{s} \in \{-1, +1\}^N$ during back-propagation to bypass the non-differentiable sign function at the boundary. 

Applying MMD in both spin and Hamiltonian bridged spaces provides a stronger distribution matching signal by constraining agreement between both the raw spin space representation and the Hamiltonian informed transformation. Note that if encoded and QPU spin space distributions perfectly match, then pushforward distributions after the Hamiltonian bridge will naturally overlap without the need for the second MMD term. 
\begin{figure}
    \centering
    \includegraphics[width=1\linewidth]{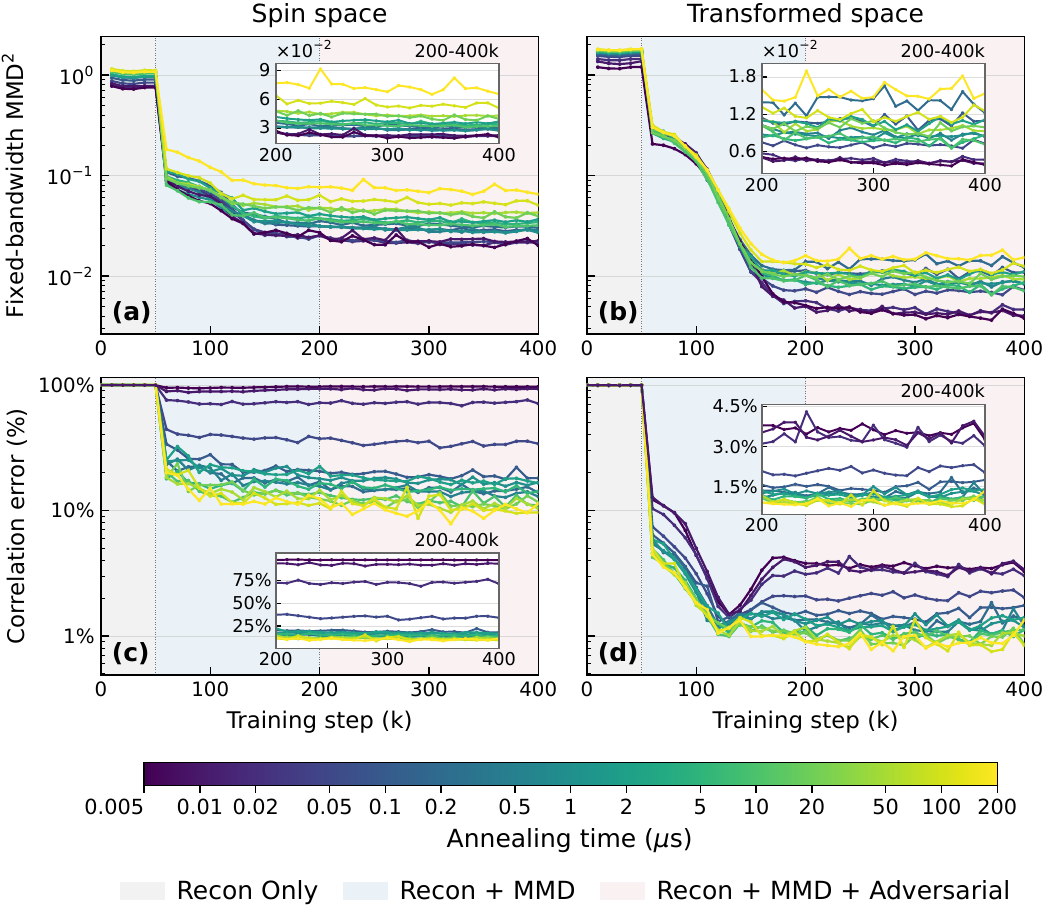}
    \caption{\textbf{Training evolution of encoder and QPU prior alignment. (a,b)}
    Squared maximum mean discrepancy ($\mathrm{MMD}^2$) between encoded CelebA64 data and QPU-prior samples in spin space and Hamiltonian-bridged space, respectively. Five kernel bandwidths fixed separately in each space across all training steps.
    \textbf{(c,d)} Normalized correlation error,
    $\|C^{\mathrm{enc}} - C^{\mathrm{QPU}}\|_F^2 / \bigl(\|C^{\mathrm{enc}}\|_F^2 + \|C^{\mathrm{QPU}}\|_F^2\bigr)$, as a percentage. 
    Here, $C^{\mathrm{enc}}$ and $C^{\mathrm{QPU}}$ are empirical correlation matrices. 
    Colors identify 15 annealing times from $5\,\mathrm{ns}$ to $200\,\mu\mathrm{s}$. Gray, blue, and pink backgrounds indicate 
    the three training phases at $0-50{,}000$, $50{,}000-200{,}000$, and $200{,}000$--$400,000$ steps as described in the end of this section. Inset panels show metrics from steps $200{,}000$--$400{,}000$ with linear vertical axes.}
    \vspace{-0mm}
    \label{fig:MMDandCE}
\end{figure}
We complement the double-space MMD prior matching objective with a generative adversarial objective in the image space between $p_{\mathrm{data}}$ and $p_{\mathrm{gen}}$. The learned discriminator provides an adaptive discrepancy measure directly between the QPU-generated image distribution and the data distribution to encourage perceptual realism and high-resolution image details that may not be captured by latent space discrepancy measures~\citep{Rudolph_2024}. The generator, comprised of $T_{\mathcal{H}}$ and $\mathcal{D}_{\theta}$, receives adversarial feedback from both reconstruction $\hat{\bm{x}}\sim p_{\mathrm{r}}$ and QPU-generated
images $\bm{x}_{\mathrm{g}}\sim p_{\mathrm{gen}}$, while the reconstruction adversarial contribution $\mathcal{L}_{\mathrm{r}}$ is absorbed in
$\mathcal{L}_{\mathrm{recon}}$ in~\cref{eq:totalobjective},
\begin{align}
\begin{aligned} 
  {\mathcal{L}}_{\mathrm{adv}} + \mathcal{L_{\mathrm{r}}} = -\mathbb{E}_{\bm{x}_{\mathrm{g}} \sim p_{\mathrm{gen}}}[D(\bm{x}_{\mathrm{g}})] -\mathbb{E}_{\hat{\bm{x}} \sim p_{{\mathrm{r}}}}[D(\bm{x}_{\mathrm{r}})].
  \label{eq:generator-adversarial}
\end{aligned}
\end{align}
Here, $D:\mathbb{R}^{C\times H\times W}\to\mathbb{R}$ denotes the projected discriminator that outputs its logit score. The expectations are estimated using minibatch means. Minimizing these terms encourages both reconstructed and generated images to receive higher discriminator scores, associated with more data-like images. We use a projected discriminator with frozen pretrained features and four trainable heads that assess images at multiple scales~\citep{sauer2021projectedgansconvergefaster}. The heads are trained separately using a standard hinge objective on real, reconstructed, and generated images, and the architecture and complete discriminator losses are given in Appendix~\cref{app:projected-discriminator}.

Model training follows a three-phase progression (Fig.~\ref{fig:MMDandCE}). The first 50k training steps during Phase I only activates training of the reconstruction losses for the autoencoder to learn a stable binary latent representation for accurate image reconstruction. From steps 50k to 200k, Phase II adds the prior matching objective to begin aligning the encoder latent distribution with the fixed QPU prior distribution while preserving reconstruction quality. From steps 200k to 400k, Phase III introduces the additional image-space adversarial objective to constrain the decoder and Hamiltonian bridged pushforward distribution of QPU prior samples to match the data distribution.  Figure~\ref{fig:MMDandCE} tracks encoder and QPU prior alignment through these stages. Averaged over steps 200k--400k and all 15 annealing times, the transformed representation shows substantially lower fixed-bandwidth $\mathrm{MMD}^2$ ($9.09\times10^{-3}$ versus $3.53\times10^{-2}$) and normalized correlation error ($1.65\%$ versus $30.12\%$) than spin space, consistent with improved encoder--prior alignment under these diagnostics.

\section{Results}

\begin{figure}
    \centering
    \includegraphics[width=1\linewidth]{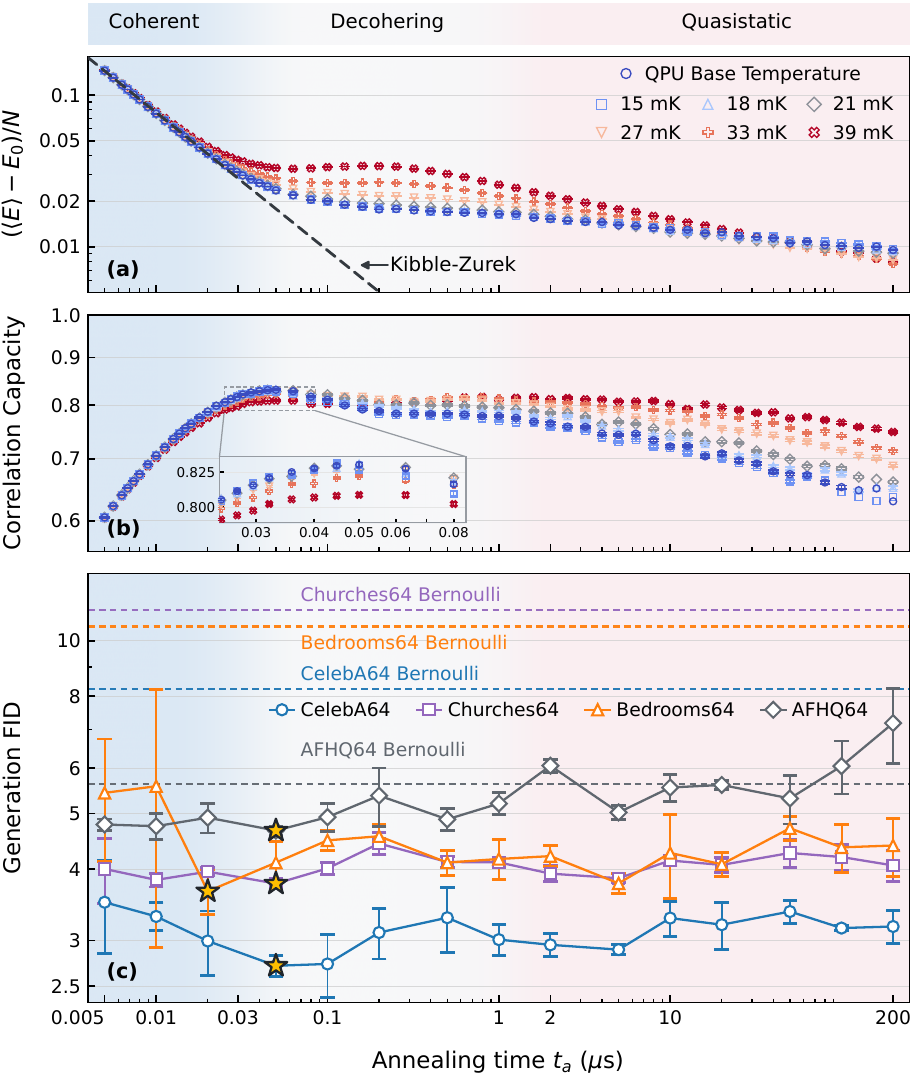}
    \caption{\textbf{Temperature dependence of residual energy density and correlation capacity, and Generation FID vs annealing time.} Panels \textbf{(a)} and \textbf{(b)} compare results at the QPU base temperature and temperature settings of $15$--$39\,\mathrm{mK}$ and annealing times ranging from $5\,\mathrm{ns}$ to $200\,\mu\mathrm{s}$ across all panels. \textbf{(a)} Residual energy density $(\langle E \rangle - E_0)/N$, uses a common sampled minimum $E_0=-7255.3676$, not a certified ground-state energy. The dashed Kibble-Zurek line is an empirical power-law fit to all residual energy densities for $t_a<20\mathrm{ns}$. A coherent system is theoretically predicted to follow this line~\citep{king2023quantumcritical}. \textbf{(b)} Correlation capacity $Q_C$ is evaluated on the same distribution according to Eq.~\eqref{eq:Capacity}. Background gradients distinguish coherent, decohering, and quasistatic regimes and their crossover ranges are illustrative rather than measured transition boundaries. The inset magnifies the capacity peak. Error bars in \textbf{(a)} and \textbf{(b)} show $\pm 1$ bootstrap sample standard deviation from $2000$ complete spin configurations per point. 
    \textbf{(c)} Generation FID versus annealing time for CelebA64, Churches64, Bedrooms64, and AFHQ64 models. Points show the mean of the best FID values from three model runs, with each run's best taken over the six EMA checkpoints from 350k to 400k training steps; error bars indicate $\pm 1$ sample standard deviation across these three best FID values. Gold stars indicate the best averaged FID values.}
    \label{fig:Overlap_MMD}
\end{figure}

We first study the properties of the quantum prior to understand its behavior at different annealing times, before examining the machine learning model. We ran the QPU on an example of spin-glass Hamiltonians discussed in Section \ref{Sec:QuantumPrior} over a range of annealing times from $5$\,ns to $200\,\mu$s and temperatures from base to $39$\,mK. Figure \ref{fig:Overlap_MMD}a  shows the mean residual energy density, $(\langle E \rangle - E_0)/N$, as functions of annealing time $t_a$ for several temperatures. The reference energy $E_0$ was the minimum energy among all samples. The base temperature was set to 9~mK on the dilution refrigerator. However, the effective qubit temperature appears to be higher, since the results at the base temperature and at 15~mK are nearly indistinguishable.
Based on the system’s qualitative response to its thermal environment, we identify three regimes, termed \textit{coherent}, \textit{decohering}, and \textit{quasistatic} and indicated by distinct colors in Fig.~\ref{fig:Overlap_MMD}(a) (see also Ref.~\citep{searching2015amin}). The crossovers between the regimes are gradual rather than sharp \. In the coherent regime (short anneal times, $t_a \lesssim 30$ ns), the anneal is too fast for the thermal environment to significantly affect the evolution. The dynamics are therefore well approximated by unitary Schr\"odinger evolution, and performance is nearly independent of temperature. The residual energy decays approximately as a power law, as expected from Kibble--Zurek dynamics~\citep{king2023quantumcritical}. The dashed line in Fig.~\ref{fig:Overlap_MMD}a shows this coherent behavior, as predicted in the absence of the environment.

As the anneal becomes slower, the system enters a second, decohering regime, in which the environment begins to excite the system away from the coherent trajectory (dashed line) it would otherwise follow. The residual energy departs upward from Kibble--Zurek scaling; at the lowest temperature, this departure begins around $t_a \approx 30$ ns. The dynamics in this regime are those of a nonequilibrium open quantum system, described by neither Schr\"odinger evolution nor equilibrium Boltzmann statistics (see Sec.~\ref{sec:supp-lindbladsim} for QPU-fitted Lindblad simulation). Early in this regime, quantum dynamics still dominate, but as the anneal slows, the thermal environment plays an increasingly important role. The influence of temperature is strongest here, since it directly sets the decoherence time and thereby shapes the dynamics. The competition between coherent and thermally activated processes can render the mean energy nonmonotonic in the annealing time.

Finally, in the third, quasistatic regime ($t_a \gtrsim 1\,\mu$s), the anneal is slow enough that the system remains in approximate local equilibrium throughout~\citep{searching2015amin}. The resulting distribution may not be a perfect global Boltzmann distribution~\citep{raymond2016global}, but excitations around each local minimum follow thermal-activation statistics. Temperature here mainly sets the equilibrium condition and has little influence on the dynamical behavior, and the mean energy decreases monotonically with $t_a$. Because the statistics can be approximated by a Boltzmann distribution, standard Boltzmann-machine training techniques become applicable in this regime.

Figure~\ref{fig:Overlap_MMD}b shows the correlation capacity, Eq.~\eqref{eq:Capacity}, as a function of annealing time across the three dynamical regimes. In the coherent regime, $Q_C$ increases with $t_a$ and reaches a peak near the boundary with the decohering regime, where the influence of quantum dynamics is strongest before the thermal environment begins to degrade it. The height of this peak decreases with increasing temperature, suggesting that the peak correlation is generated by coherent Kibble--Zurek dynamics and suppressed by the thermal environment. At longer anneal times, however, thermal excitations raise the capacity again by breaking up strongly correlated spin clusters, thereby increasing the effective dimensionality. We observe similar behavior in other Hamiltonians drawn from the same distribution of $J$ couplings (see Appendix~\ref{app:spectralcapacity}).

We use the same spin-glass Hamiltonian studied above as the prior of our generative model. Training and and generation were performed at the base temperature. We quantify generation quality with the standard Fréchet Inception Distance (FID)~\citep{heusel2017fid}, computed between the Inception-network features of 50,000 generated images and those of the dataset images; a lower FID indicates closer agreement between the two distributions. For the four datasets CelebA64, Churches64, Bedrooms64, and AFHQ64, Fig.~\ref{fig:Overlap_MMD}c plots the resulting FID as a function of the annealing time of the QPU prior. 
Note that the FID error bars are estimated from only three runs of different training seeds (due to expense), so one should interpret a significant fraction of small and large confidence intervals as statistical outliers, with the typical scale being informative. These results indicate that low FID models can be trained at a variety of annealing times but minima in expectation are well resolved near $50\,$ns.

Horizontal dashed lines show the FID of baseline models using the same model but a uniform Bernoulli prior. The QPU prior yields a significantly lower FID than the Bernoulli baseline, except for AFHQ, which we attribute to its small dataset. The minimum FID occurs within the coherent regime or near its boundary with the decohering regime, where the correlation capacity peaks. This suggests that critical correlations created by quantum dynamics play a role in improving generative performance. 

Table~\ref{tab:generation_fid} compares the best FID obtained by our model against representative multi-step and one-step generative models across datasets CelebA64, Churches64, Bedrooms64, and additionally FFHQ256 (trained only at $t_a = 50$\, ns) as a high-resolution image dataset. AFHQ64 is not included in this comparison because we did not find matching published FID results for the selected baselines. Across these datasets, our model achieves state-of-the-art performance among most of the one-step models compared to and is competitive with broader generative models. Newer one-step models, such as flow maps and consistency models~\cite{NEURIPS2025_2ff3605c, pmlr-v202-song23a}, may achieve lower FID but are not included because we found no matching published benckmarks for these datasets. StyleGAN also generates in one step but lacks a native image encoder and reconstruction capabilities~\cite{karras2019stylebasedgeneratorarchitecturegenerative}. 
Its adversarial training can produce high-fidelity samples but is susceptible to instabilities, and may result in models incompletely covering the data distribution~\cite{Rombach_2022_CVPR}.

\begin{table}[t]
    \centering
    \footnotesize
    \setlength{\tabcolsep}{2pt}
    \renewcommand{\arraystretch}{1.05}

    \caption{Best unconditional image generation FID ($\downarrow$) across all annealing times.
    Bedrooms and Churches are LSUN datasets at $64\times64$ resolution.
    FFHQ and CelebA are evaluated at $256\times256$ and $64\times64$
    resolution, respectively.}
    \label{tab:generation_fid}

    \resizebox{\columnwidth}{!}{%
    \begin{tabular}{@{}lccccc@{}}
        \toprule
        Model & Steps & Bedrooms & Churches & FFHQ & CelebA \\
        \midrule
    
        \multicolumn{6}{l}{\textit{Multi-step models}} \\[2pt]
        Diff. EBM~\cite{gao2021learning}
            & 180   & 8.98 & 7.02 & -- & 5.98 \\
        SCDM~\cite{bao2022conditionalgenerativemodelsbetter}
            & 1,000 & 2.25 & -- & -- & 1.91 \\
        LDM-4~\cite{Rombach_2022_CVPR}
            & 200   & -- & -- & 4.98 & -- \\
        VAEBM~\cite{xiao2021vaebm}
            & 20    & -- & 13.51 & -- & 5.31 \\
        D2C~\cite{sinha2021d2c}
            & 100   & -- & -- & 13.04 & 5.70 \\
    
        \midrule
        \multicolumn{6}{l}{\textit{One-step models}} \\[2pt]        NVAE~\cite{NEURIPS2020_e3b21256,sinha2021d2c,xiao2021vaebm}
            & 1 & -- & 41.3 & 26.02 & 14.74 \\
        VAE+EBM~\cite{Han_2020_CVPR}
            & 1 & 27.3 & -- & -- & 24.7 \\
        EC-VAE~\cite{luo2025energy}
            & 1 & -- & 4.28 & -- & 2.71 \\
        StyleGAN~\cite{karras2019stylebasedgeneratorarchitecturegenerative,Rombach_2022_CVPR}
            & 1 & -- & -- & \textbf{4.16} & -- \\
        Ours (mean)
            & 1 & 3.66 & 3.77 & 6.95 & 2.71 \\
        Ours (best)
            & 1 & \textbf{3.25} & \textbf{3.67}
                & 6.77 & \textbf{2.49} \\
    
        \bottomrule
    \end{tabular}%
    }

    \smallskip
    \parbox{\columnwidth}{\scriptsize
        A dash indicates that no matching dataset result was evaluated.
    }
\end{table}
To better understand the error bars on the generated-image FID, we examine its variability across three trials each, varying the training seed, the QPU sample bank, and the Hamiltonian realization. Because model training is costly, we perform this study at a single annealing time of $50\,\mathrm{ns}$ on Celeba64. In Table~\ref{tab:celeba64_fid_variability}, we compare different training seeds with the same Hamiltonian and QPU sample banks, different QPU sample banks for the same Hamiltonian, and lastly, different realizations of both $J$ and $h$, drawn from the same distributions. To reduce acquisition costs, we draw prior batches during training from a fixed bank of $10^7$ QPU samples rather than querying the QPU at every step. The modest FID variability across independently acquired QPU sample banks supports the practical use of fixed bank training.

\begin{table}[h]
    \centering
    \small
    \setlength{\tabcolsep}{3.5pt}
    \renewcommand{\arraystretch}{1.15}

    \caption{CelebA64 generation FID variability at 50\,ns with mean $\pm$ sample SD across three runs,
    using each run's best FID over six EMA checkpoints
    from 350k to 400k steps.}
    \label{tab:celeba64_fid_variability}

    \begin{tabular*}{\columnwidth}{@{\extracolsep{\fill}}lccc@{}}
        \toprule
        \textbf{Metric}
            & Training seeds
            & QPU banks
            & Hamiltonians \\
        \midrule
        FID $\pm$ SD
            & $2.71 \pm 0.111$
            & $2.56 \pm 0.0675$
            & $2.87 \pm 0.227$ \\
        \bottomrule
    \end{tabular*}
    \vspace{-2mm}
\end{table}

\section{Conclusions}

We have introduced a hybrid quantum-classical generative modeling approach in which a quantum annealing processor provides a prior for the latent space of an autoencoder. Rather than treating the QPU as an approximate Boltzmann sampler, we exploit fast coherent annealing dynamics to prepare bitstring distributions generated by a random spin-glass Hamiltonian on a highly connected 4096-qubit working subgraph of an Advantage2 quantum annealing processor with 35,501 couplers. These distributions are defined over a large number of binary variables and carry rich correlation structure, making them suitable candidates for complex latent priors.

Using such a prior required new methods for distribution matching and training. Because fast-annealed distributions can be sampled but not evaluated, we align the classical autoencoder with the quantum prior using maximum mean discrepancy (MMD) as a differentiable distance between encoded data and QPU-sampled bitstrings. 
We introduce Hamiltonian-informed bridges to transform binary spin variables into effectively continuous variables which provide an inductive bias that is efficiently exploitable by the autoencoder. We apply MMD in both original spin and transformed spaces and observe much better distribution alignment after transformation compared to before as evidenced by lower fixed-bandwidth MMD discrepancy measures and correlation errors across various trained anneal durations.

After training, new images are generated by sampling the quantum annealer and passing the resulting bitstrings through the decoder in a single pass. The QPU prior yields substantially lower FID than a Bernoulli prior in the same architecture. Our model achieves state-of-the-art FID performance among one-step generation models with published results across majority of the tested datasets, and is competitive with iterative diffusion and energy-based models. 

\begin{table}[h]
    \centering
    \small
    \setlength{\tabcolsep}{3.5pt}
    \renewcommand{\arraystretch}{1.15}

    \caption{QPU prior, GPU decoder, and total generation timing ($\mu s$) and energy (mJ) cost breakdown per $64\times64$
    CelebA image, with 50\,ns annealing for batch size 2048.}
    \label{tab:generation_cost}

    \begin{tabular*}{\columnwidth}{@{\extracolsep{\fill}}l rrrr r r@{}}
        \toprule
        & \multicolumn{4}{c}{\textbf{QPU}}
        & \multicolumn{1}{c}{\textbf{GPU}}
        & \multicolumn{1}{c}{\textbf{Total}}
        \\
        \cmidrule(lr){2-5}\cmidrule(lr){6-6}\cmidrule(lr){7-7}
        \textbf{Metric}
            & \multicolumn{1}{c}{Prog.}
            & \multicolumn{1}{c}{Anneal}
            & \multicolumn{1}{c}{Readout}
            & \multicolumn{1}{c}{Delay}
            & \multicolumn{1}{c}{Dec.}
            & \multicolumn{1}{c}{Gen.} \\
        \midrule
        Time ($\mu$s) & 16.2 & 0.05 & 59.4 & 20.6 & 653.1 & 749.4 \\
        En (mJ) & 202 & $0.625$ & 743 & 256 & 392 & 1594 \\
        \bottomrule
    \end{tabular*}

    \smallskip
    {\footnotesize Programming is amortized across the batch.
    Delay excludes queue/network time. Samples averaged over 20 warmed trials.}
\end{table}

Our model generates each image in a single step, from one QPU sample followed by one generator forward pass. This avoids the repeated neural-network evaluations required by multi-step diffusion or flow-matching models. Table~\ref{tab:generation_cost} reports the per-image timing breakdown and energy estimates for both the QPU prior and the GPU decoder used during generation, with QPU power assumptions taken from Ref.~\citep{m9jd-z9my}. We assumed maximum GPU board power: $600$W for an NVIDIA RTX PRO 6000 ~\citep{nvidia_rtxpro6000}. The fundamental lower limit on QPU sampling time is the $50$\,ns anneal, which is the real quantum computation time. In practice, sampling from the QPU also incurs programming, readout, and delay times imposed by current hardware. These overheads are not fundamental and can, in principle, be reduced through engineering.

Beyond this performance, our results link generative quality to the quantum correlations in the prior. FID is lowest at short annealing times, where coherent evolution dominates, and degrades as thermal effects become important. In this regime, correlations are generated by quenching through the quantum spin-glass phase transition, and the quantum prior is closer to a Born machine than a Boltzmann machine. To characterize these correlations, we introduced the correlation capacity $Q_C$, a spectral measure of their effective dimensionality. We observe that $Q_C$ peaks at the boundary between the coherent and decohering regimes, close to where the FID is minimal. The peak decreases with temperature, consistent with thermal excitation eroding the useful quantum correlation structure. 

We regard this work as a first step toward integrating quantum computation into advanced AI models, and achieving competitive performance. Our aim was not to demonstrate quantum advantage, but to establish the feasibility of such integration and to highlight the role that quantum dynamics may play in generative AI. Several future directions follow naturally. Training the prior itself in the coherent regime, adding hidden variables to the prior, generating labeled data by conditioning the prior, exploring other operational modes of the quantum processor, such as analog-digital quantum computation~\citep{deshpande2026analogdigitalquantumcomputingquantum}, and benchmarking systematically against classical alternatives. As processors grow in scale, connectivity, and coherence, such studies will bring into reach quantum priors that offer a genuine advantage in practical generative modeling, whether in generation quality, speed, or energy consumption.

\section{Acknowledgments}
The authors are grateful for the D-Wave teams whose work in designing, fabricating, deploying, and calibrating the QPU enabled this research. We thank Pratik Sathe, Majid Kheirkhah, and Calvin Tran for helpful discussions, and Joel Pasvolsky and Michael Eisenstein for editing the final manuscript.
\appendix

\section{Spectral entropy and correlation capacity}
\label{app:spectralcapacity}

The correlation structure of the spin distribution can be characterized through the Pearson correlation matrix
\be
C_{ij} = \bigg\langle \bigg({s_i - \langle s_i \rangle \over \sqrt{1 - \langle s_i \rangle^2} } \bigg) \bigg({s_j - \langle s_j \rangle \over \sqrt{1 - \langle s_j \rangle^2} } \bigg) \bigg\rangle.
\ee
Diagonalizing $C$ provides a natural decomposition of the correlations into the principal components. Its eigenvectors identify orthogonal directions of variation in the distribution, while the corresponding eigenvalues $\lambda_n$ quantify the variance along each direction. Together, they characterize how fluctuations are distributed among the collective modes of the system. For a Bernoulli distribution transformed to Ising variables, all covariance eigenvalues are equal, $\lambda_n=1$, reflecting the absence of interspin correlations. As correlations develop, the eigenvalue spectrum becomes increasingly nonuniform, with certain principal components acquiring larger eigenvalues at the expense of others. In strongly correlated systems, the variance becomes concentrated in a small number of dominant modes, while many eigenvalues vanish. This reflects a reduction in the effective dimensionality of the distribution, as strongly correlated degrees of freedom behave collectively rather than independently.

To quantify the effective dimensionality of the spin distribution and its dependence on correlations, we use the Rényi spectral entropy~\citep{Information:112906}. We first introduce the normalized eigenvalues of the Pearson correlation matrix,
\be
\rho_n = \frac{\lambda_n}{\sum_m \lambda_m} = \frac{\lambda_n}{N},
\ee
where $\rho_n$ represents the fraction of the total variance captured by the $n$-th principal component. Treating $\{\rho_n\}$ as a probability distribution over the eigenmodes, we define the Rényi-$\alpha$ spectral entropy as
\be
H_\alpha(\rho) = \frac{1}{1-\alpha}\ln\sum_n \rho_n^\alpha.
\ee
Unlike the entropy of the underlying spin distribution, which is defined over an exponentially large configuration space of size $2^N$, the spectral entropy characterizes the distribution of variance across at most $N$ principal components. It therefore measures the effective dimensionality of the covariance spectrum rather than the microscopic configurational entropy.

We define the Rényi-$\alpha$ effective dimension as
\be
N_\alpha = \exp[H_\alpha(\rho)].
\ee
This quantity characterizes the effective number of principal components contributing to the total variance. The parameter $\alpha$ controls the sensitivity to modes with small spectral weights: decreasing $\alpha$ gives greater importance to weakly contributing modes, whereas increasing $\alpha$ emphasizes dominant modes.

Of particular interest are the effective dimensions $N_0$ and $N_{1/2}$. The former counts the number of nonzero correlation eigenvalues,
\be
N_0 = \operatorname{rank}(C),
\ee
while the latter is given by
\be
N_{1/2} = \left(\sum_n \sqrt{\rho_n}\right)^2.
\ee
The physical significance of $N_{1/2}$ becomes apparent through its connection to the Bhattacharyya fidelity~\citep{bhattacharyya1943measure}, which quantifies the overlap between two probability distributions $p$ and $p'$,
\be
F_B(p,p') = \sum_n \sqrt{p_n p'_n}.
\ee
This coefficient equals unity for identical distributions and decreases as their overlap diminishes. A measure of the distance between the two distributions is given by the Bhattacharyya distance
\be
D_B(p,p') = - \ln F_B(p,p').
\ee

Taking $p_n=\rho_n$ and $p'_n=u_n=1/N$, the distribution of eigenmodes induced by an uncorrelated Bernoulli distribution, we obtain
\be
F_{\rm B}(\rho,u) = \frac{1}{\sqrt{N}}\sum_n\sqrt{\rho_n}.
\ee
It follows that
\be
H_{1/2}(\rho) = \ln N - 2 D_{\rm B}(\rho,u),
\ee
or equivalently,
\be
N_{1/2} = N F_{\rm B}^2(\rho,u).
\ee
For independent Bernoulli spins, all eigenvalues are equal, yielding $F_{\rm B}=1$ and $N_{1/2}=N$. Correlations generally redistribute the variance among collective modes, producing a nonuniform spectrum and reducing $N_{1/2}$.

To distinguish the redistribution of variance among multiple modes from the complete locking of degrees of freedom into a single collective mode, we introduce the normalized correlation capacity
\be
Q_C = \frac{N_0-N_{1/2}}{N} = \frac{\operatorname{rank}(C)}{N}
-F_{\rm B}^2(\rho,u).
\ee
This expression highlights two complementary aspects of the covariance spectrum: the fraction of available modes and their departure from uniform spectral weighting. A large $Q_C$ indicates that many correlated modes remain available while their contributions to the total variance are strongly nonuniform.
\begin{figure}
    \centering
    \includegraphics[width=1\linewidth]{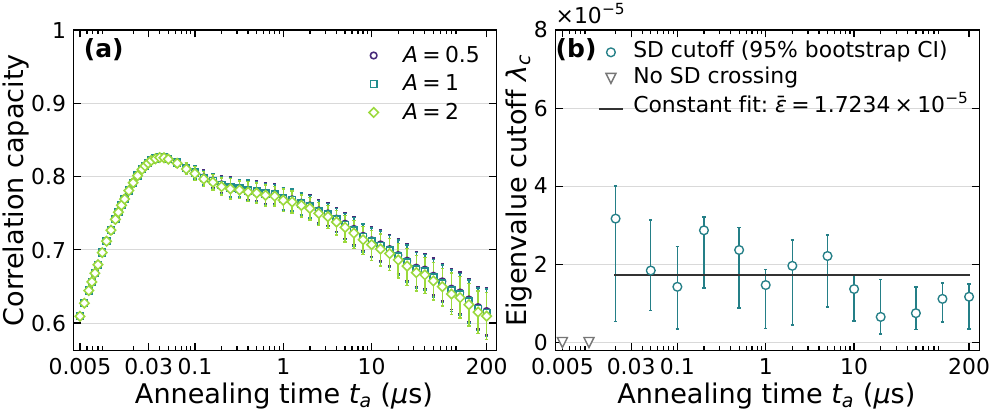}
    \caption{
    \textbf{Correlation capacity and eigenvalue-cutoff calibration versus annealing time
    for $N=4096$ and $h_{\max}=0.05$.}
    \textbf{(a)} Mean Pearson correlation capacity across ten disorder realizations
    at 60 annealing times, using 10,000 readouts per realization and time. The three curves use the fitted mean cutoffs for various sample SD scalings $A=0.5$, $1$, and $2$ (refer to Eq.~\ref{eq:cutoff}).
    \textbf{(b)} Eigenvalue cutoff estimated from ten repeated 10,000-read matrices
    of the prior Hamiltonian at 15 annealing times. The solid line is the unweighted constant fit over the
    13 times from $0.02$ to $200\,\mu\mathrm{s}$. Triangles denote no crossing and are excluded from the fit. Error bars in both \textbf{(a)} and \textbf{(b)} show 95\% bootstrap percentile intervals.
    }
    \vspace{-0mm}
    \label{fig:appendixcapacity}
\end{figure}
For a Bernoulli distribution, all $N$ covariance modes contribute equally, giving $N_0=N_{1/2}=N$ and hence $Q_C=0$.
At the opposite extreme, a fully correlated (zero-temperature) ferromagnetic distribution has only one nonzero covariance eigenvalue, yielding $N_0=N_{1/2}=1$ and, again $Q_C=0$. Between these limits, the emergence of collective correlations can produce a hierarchy of modes with unequal spectral weights, resulting in a finite $Q_C$.

The correlation capacity thus characterizes the coexistence of multiple fluctuation modes together with a nonuniform distribution of variance among them. We emphasize that $Q_C$ is not a general measure of interspin correlations: it captures only pairwise (second-order) correlations and ignores higher-order ones, which also play an important role in machine learning. In other words, while $Q_C$ provides a good signal of merit to compare distributions for machine learning applications, it should not be regarded as a definitive measure. We therefore use it to examine how the spectral structure of distributions generated by quantum annealing relates to generative performance.

Physical distributions, including low (non-zero) temperature ferromagnets and those generated by quantum annealing, can exhibit a tail of vanishingly small eigenvalues. These eigenvalues are both difficult to resolve, and irrelevant to the significant modes of variation we are attempting to capture in a capacity metric. To remedy this effect we can measure the spectrum with respect to a fixed practical batch size that characterizes the variability we wish to highlight. For a single QPU programming the sampling set size is limited to 10,000 reads (or approximately 1 second of QPU time) which represents a practical operating time scale in current generation processors. We use 10,000 reads for main-text figures.  
At base temperature we measure the mean ($\bar\lambda_k$) and standard deviation ($\sigma_k$) of each spectral component averaged over 10 Pearson correlation matrices with 10,000 reads each. As a regularization, we exclude components that are poorly resolved, i.e., those with $\bar\lambda_k - A\sigma_k < 0$, where $A$ scales the standard deviation ($A=1$ for the main-text data). This defines a cutoff
\be
\lambda_c = \bar \lambda_{k_c} = A\sigma_{k_c},
\label{eq:cutoff}
\ee
where $k_c$ is the index of the first eigenvalue whose error bar reaches zero.

As shown in Fig.~\ref{fig:appendixcapacity}, the correlation capacity trends presented in the main text are robust upon averaging over ten Hamiltonian instances and significant variations in $A$. The smallest eigenvalue maintained under regularization also proves weakly dependent on anneal duration (Fig.~\ref{fig:appendixcapacity}(b)), perhaps indicating that a similar number of significant modes are relevant across a broad range of anneal durations. To further simplify analysis we fix this value to the common mean shown, $\lambda_c = 1.7234\times10^{-5}$. This cutoff is then applied to data at all temperatures and anneal durations in the main text figure. Convergence of highest ranked eigenvalues is necessary but not sufficient for convergence of the associated eigen-subspace, a more complex heuristic could account for this, but we found this simple regularization method to work well.

\section{Maximum mean discrepancy}
\label{app:MMD}
In this work, we investigate the use of maximum mean discrepancy (MMD) \citep{gretton2012kernel}, an integral probability metric~\cite{muller1997integral} equipped with computationally efficient and statistically unbiased estimators. 
MMD has its origins in measures between high-dimensional probability distributions, particularly through the Fortet-Mourier metric~\citep{fortet1953convergence}. We use MMD to train the encoder and the Hamiltonian informed transformation to encode data into distributions that are close to those generated by the quantum annealing prior.

For two probability distributions $p$ and $q$, consider the integral probability metric
\begin{align}
    D(p, q, \mathcal{F}) = \sup_{f\in \mathcal{F}} |\mathbb{E}_{\bm{z}\sim p}[f(\bm{z})] - \mathbb{E}_{\bm{z}\sim q}[f(\bm{z})]|,
\end{align}
defined for a function class $\mathcal{F}$. 
When $\mathcal{F}$ is the class of bounded continuous functions, $D(p,q,\mathcal{F})=0$ if and only if $p=q$~\cite{dudley2002real}.
Computing this distance requires finding the function in $\mathcal{F}$ whose expectations under $p$ and $q$ differ the most.
In practice, this becomes tractable by taking $\mathcal{F}$ to be the unit ball of a universal reproducing kernel Hilbert space~\cite{smola2007hilbert,gretton2012kernel}.
In this case, the metric is referred to as the MMD, which retains the property $\mathrm{MMD}_k(p,q) = 0$ if and only if $p=q$ when the kernel $k$ is characteristic. A kernel is characteristic if distinct probability distributions have distinct kernel mean embeddings in its reproducing kernel Hilbert space.

A reproducing kernel Hilbert space is a Hilbert space of functions $\mathcal{H} = \{f\}$ that map an input space $\mathcal{Z}$ to $\mathbb{R}$ along with an inner product $\langle \cdot, \cdot \rangle_\mathcal{H}$ such that for every $\bm{z}\in \mathcal{Z}$ and for every $f\in\mathcal{H}$, there exists a unique function $k(\bm{z}, \cdot)\in\mathcal{H}$ such that
\begin{align}
    f(\bm{z}) = \langle f, k(\bm{z}, \cdot)\rangle_\mathcal{H}.
\end{align}
This allows the definition of the kernel function (now acting on two inputs) as
\begin{align}
    k(\bm{z}, \bm{z} ') = \langle k(\bm{z}, \cdot), k(\bm{z} ', \cdot)\rangle_\mathcal{H},
\end{align}
and is called the reproducing kernel of $\mathcal{H}$.
By defining $\mu_p =\mathbb{E}_{\bm{z}\sim p}[k(\bm{z}, \cdot)]$ it can be shown (using the triangle inequality) that~\citep{gretton2012kernel}
\begin{align}
    D(p, q, \mathcal{F}) = |\mu_p - \mu_q|.
\end{align}
The squared MMD can therefore be estimated by sampling $N$ samples $\{\bm{z}_i\}$ from $p$ and $M$ samples $\{\bm{\xi}_j\}$ from $q$ and computing the following unbiased estimator
\begin{widetext}
    \begin{align}
    \widehat{\text{MMD}}^2 = \frac{1}{N(N-1)}\sum_{i\neq j}^N k(\bm{z}_i, \bm{z}_j) + \frac{1}{M(M-1)}\sum_{i\neq j}^M k(\bm{\xi}_i, \bm{\xi}_j) - \frac{2}{MN}\sum_{i=1}^N\sum_{j=1}^M k(\bm{z}_i, \bm{\xi}_j).\label{eq:MMDshortempirical}
\end{align}
\end{widetext}
Our distributional prior loss consists of two MMD losses acting in both the spin space and the Hamiltonian-bridged space. These are evaluated between batches of $B_p$ binary encoded samples and QPU-sampled spins, $\mathcal{B}_{\mathrm{E}}=\{\bm{s}_{\mathrm{enc}}^{(i)}\}_{i=1}^{B_e}$ and $\mathcal{B}_{\mathrm{Q}}=\{\bm{s}_{\mathrm{QPU}}^{(i)}\}_{i=1}^{B_p}$:
\begin{align}
\begin{aligned} 
  \widehat{\mathcal{L}}_{\mathrm{prior}}(\mathcal{B}_{\mathrm{E}}, \mathcal{B}_{\mathrm{Q}}) \; = \!\!\! \sum_{\tau\in\{\mathbb{I},T_{\mathcal{H}}\}} \!\!\! \lambda_{\tau} \widehat{\text{MMD}}^2 \! \left(\tau(\mathcal{B}_{\mathrm{E}}),\tau(\mathcal{B}_{\mathrm{Q}})\right).
\end{aligned}
\label{eq:dualspaceMMDempirical}
\end{align}
Here, $\tau$ acts on each sample in a batch. The summation over
the identity transformation $\mathbb{I}$ and the
Hamiltonian-informed bridge $T_{\mathcal{H}}$ compactly denotes
matching in both spaces. The coefficient $\lambda_\tau$ weights
the contribution from each corresponding space. Each MMD term
is computed using~\cref{eq:MMDshortempirical}, with
$N=B_e=160$ (the batch size of the autoencoder),
$M=B_p=1024$ (the number of QPU reads),
$\bm{z}_i=\tau(\bm{s}_{\mathrm{enc}}^{(i)})$, and
$\bm{\xi}_j=\tau(\bm{s}_{\mathrm{QPU}}^{(j)})$.
Both batches pass through the same transformation for the
bridged-space term. In our model, we use equal weights in both
spaces, $\lambda_{\mathbb{I}}=\lambda_{T_{\mathcal{H}}}=0.5$.

Using a nonparametric sampling-based objective such as MMD (\cref{eq:MMDshortempirical}) is appropriate given that fast-anneal dynamics for spin-glass models do not permit practical parametric models~\cite{king2025beyondclassical}.
When control errors or open-system non-equilibrium effects are considered, the challenge of parametric modeling is made even harder.
\section{Projected discriminator}
\label{app:projected-discriminator}

We use a projected discriminator to assess images through a fixed pretrained feature representation~\citep{sauer2021projectedgansconvergefaster}. An EfficientNet-Lite0 backbone extracts four hierarchical feature maps. Frozen channel projections and top-down cross-scale mixing feed four trainable convolutional heads. These heads use spectral-normalized convolutions, batch normalization, and LeakyReLU activations, producing spatial logits at multiple feature scales. The backbone and projection weights remain frozen throughout training of the discriminator.

Image pixel values are mapped to $[-1,1]$, subjected to differentiable color, translation, and cutout augmentation, and resized to $224\times224$ before feature extraction. The discriminator assigns each image a scalar score, with higher values favoring classification as real and lower values favoring classification as fake. If we let $d_\ell(\bm{x})$, $\ell=1,\ldots,L$, denote the logits collected from all discriminator heads and spatial positions, the scalar image score is their mean:
\begin{equation}
D(\bm{x})=\frac{1}{L}\sum_{\ell=1}^{L}d_\ell(\bm{x}).
\end{equation}
Both the individual logits and their mean are unconstrained real-valued scores, not probabilities.

The discriminator is trained with a hinge objective that treats both reconstructions $\hat{\bm{x}}\sim p_{\mathrm{r}}$ and QPU-generated images $\bm{x}_{\mathrm{g}}\sim p_{\mathrm{gen}}$ as fake examples:
\begin{align}
&\mathcal{L}_D = \mathcal{L}_{D\text{-real}} + \frac{1}{2}\mathcal{L}_{D\text{-fake-recon}} + \frac{1}{2}\mathcal{L}_{D\text{-fake-gen}},\\
&\mathcal{L}_{D\text{-real}} = \mathbb{E}_{\bm{x}\sim p_{\mathrm{data}}}\left[\frac{1}{L}\sum_{\ell=1}^{L}\max(0,1-d_\ell(\bm{x}))\right],\\
&\mathcal{L}_{D\text{-fake-recon}} = \mathbb{E}_{\hat{\bm{x}}\sim p_{\mathrm{r}}}\left[\frac{1}{L}\sum_{\ell=1}^{L}\max(0,1+d_\ell(\hat{\bm{x}}))\right],\\
&\mathcal{L}_{D\text{-fake-gen}} = \mathbb{E}_{\bm{x}_{\mathrm{g}}\sim p_{\mathrm{gen}}}\left[\frac{1}{L}\sum_{\ell=1}^{L}\max(0,1+d_\ell(\bm{x}_{\mathrm{g}}))\right].
\label{eq:projected-discriminator-loss}
\end{align}
The hinge loss is applied to each logit before averaging, rather than to the scalar score $D(\bm{x})$. These penalties encourage logits of at least $+1$ for real images and at most $-1$ for fake images. The factors of $1/2$ balance the combined contribution of the two fake image streams against the real image term. The generator receives the adversarial feedback from both reconstructed and QPU generated images as described in~\cref{eq:generator-adversarial}.
Minimizing these terms encourages both image streams to receive higher discriminator scores. The reconstruction contribution $\mathcal{L}_{\mathrm{r}}$ is included in $\mathcal{L}_{\mathrm{recon}}$ in~\cref{eq:totalobjective}.

All expectations include image sampling and random augmentation steps and are estimated using minibatch means, and discriminator updates use detached images produced by the model and optimize only the trainable heads. Generator updates then hold the discriminator parameters fixed while propagating gradients through its frozen feature pipeline to $T_{\mathcal{H}}$ and $\mathcal{D}_{\theta}$, and through the reconstruction path to the encoder. QPU samples are treated as fixed inputs, with no gradients propagated through QPU sampling.
\bibliography{paper,soft}
\clearpage
\onecolumngrid

\section*{Supplemental Material}

\setcounter{section}{0}
\renewcommand{\thesection}{S\arabic{section}}
\section{Model Architecture} \label{sec:modelarch}
\subsection{Binary autoencoder and Hamiltonian-informed decoder}
The convolutional autoencoder uses VQGAN-style residual and self-attention
blocks~\citep{esser2021vqgan} and its binary latent encoding follows
Ref.~\citep{wang2023binarylatentdiffusion}. To accommodate the correlated
QPU prior, a transformer-based attention projector replaces the pointwise
binary projection before binarization. For the $64\times64$ RGB experiments, the binary latent tensor has $16$
channels and spatial resolution $16\times16$. Flattening this tensor gives
$N=16\times16\times16=4096$ spin variables. Reconstruction and generation use
the same Hamiltonian-informed transforms, learned embedding, and
convolutional generator, where only the source of the latent spins is different.
\subsubsection{Encoder}
The encoder first applies a $3\times3$ convolution from three image channels to
$128$ feature channels. It then processes three resolution levels,
$64\times64$, $32\times32$, and $16\times16$, with $128$, $256$, and $512$
channels, respectively. Each level contains two residual blocks. A residual
block contains two $3\times3$ convolutions, normalization, and SiLU
activations and a $1\times1$ projection adjusts the residual branch when the
channel count changes. Between levels, a stride-two $3\times3$ convolution
performs downsampling, with asymmetric zero padding on the right and bottom.
The convolutional encoder and generator use affine group
normalization with $32$ groups and numerical constant $10^{-6}$.

Spatial self-attention is applied at $16\times16$ resolution. The central
bottleneck also contains a residual block, a self-attention block, and a second
residual block. A
normalization layer and a final $3\times3$ convolution produce the
$256$-channel encoder feature tensor at $16\times16$ resolution.
\subsubsection{Binary latent representation}
The binary projector operates on the $256$ spatial positions of the encoder
feature map. A $1\times1$ convolution projects features to width $256$, and
learned positional embeddings are added before four pre-layer-normalized
transformer encoder blocks. Each block has eight attention heads, a GELU
feed-forward network of width $1024$, and zero dropout. A final layer
normalization and position-wise linear map produce $16$ logits per spatial
position. This attention projector replaces the simple convolutional binary projection. The logits are scaled towards
unit RMS across the $16$ channels at each position, using a detached RMS
denominator clamped at $0.1$.

Following the main-text notation, the complete encoder, including attention
projection and logit scaling, produces continuous logits
$\boldsymbol{z}=\mathcal{E}_{\phi}(\boldsymbol{x})$. The forward binary
representation is $\boldsymbol{s}=\operatorname{sign}(\boldsymbol{z})$,
with the zero-threshold convention
\begin{equation}
 s_i=\begin{cases}+1,&z_i\geq0,\\-1,&z_i<0.\end{cases}
\end{equation}
Gradients are propagated using the tanh straight-through construction
\begin{equation}
 s_i^{\mathrm{ST}}=\operatorname{sg}(s_i)+\tanh(z_i)
                  -\operatorname{sg}\!\left(\tanh(z_i)\right),
\end{equation}
where $\operatorname{sg}$ denotes stop-gradient. Thus the forward pass uses
two-valued spins, while the backward pass follows the derivative of the smooth
tanh surrogate. Encoding, binarization, and image decoding are
deterministic for fixed model parameters. QPU samples provide binary spin vectors
with the same shape and enter the same decoder as the encoder-produced spins.
\subsubsection{Hamiltonian-informed latent transformation and embedding}

The Hamiltonian-informed bridge maps the flattened spin vector
$\boldsymbol{s}\in\{-1,+1\}^{N}$ to continuous decoder variables
$\boldsymbol{y}=T_{\mathcal{H}}(\boldsymbol{s})\in\mathbb{R}^{N}$.
Following the main-text notation, the local transformation is
\begin{equation}
 T^L(\boldsymbol{s})=\mathbf{s} \odot (\mathbf{J}\mathbf{s} + \mathbf{h}),
 \qquad T_i^L(\boldsymbol{s})=s_i\left(h_i+\sum_j J_{ij}s_j\right),
\end{equation}
where $J$ and $\boldsymbol{h}$ are respectively the fixed coupling matrix and longitudinal
field vector supplied to the decoder, and $\odot$ denotes element-wise
multiplication. The longitudinal field contribution is retained in this local branch.

For the global branch, let $J U_n=\lambda_n U_n$ and collect $M$ orthonormal
eigenvectors as the columns of $\tilde U\in\mathbb{R}^{N\times M}$.
The projected coordinates are $\boldsymbol{c}=\tilde U^{\mathsf T}\boldsymbol{s}$.
For a retained mode $n$, the corresponding main text energy term is
$E_n^G(\boldsymbol{s})=\lambda_n c_n^2$. The mixing network acts on
$\boldsymbol{c}$ rather than on the squared global energy terms, preserving
the signs of the mode coordinates. Modes are ordered by decreasing
$|\lambda_n|$, but the trained models retain the full eigenspace,
$M=N=4096$.

The complete bridge is
\begin{align}
 \boldsymbol{y}&\equiv T_{\mathcal{H}}(\boldsymbol{s})
     =\mathcal{N}\!\left[\mathbf{s} \odot (\mathbf{J}\mathbf{s} + \mathbf{h})\right]+\gamma\mathcal{N}\!\left[
     \boldsymbol{s}+\tilde U f_{\theta}
     \!\left(\tilde U^{\mathsf T}\boldsymbol{s}\right)\right],
 \qquad \gamma=\sigma(\eta)\in(0,1).
\end{align}
Here $\sigma$ is the sigmoid function, and the two-layer perceptron
$f_{\theta}:\mathbb{R}^{M}\to\mathbb{R}^{M}$ is
\begin{equation}
 f_{\theta}(\boldsymbol{c})=W_2\operatorname{SiLU}
     \!\left(W_1\boldsymbol{c}+\boldsymbol{b}_1\right)+\boldsymbol{b}_2,
\end{equation}
with $W_1\in\mathbb{R}^{128\times M}$ and
$W_2\in\mathbb{R}^{M\times128}$. Both $W_2$ and $\boldsymbol{b}_2$ are
initialized to zero. The original spin contribution provides the identity
skip connection within the global branch.

RMS normalization is applied independently to each branch and each image,
over all $N$ spin-index components:
\begin{equation}
 \mathcal{N}[\boldsymbol{v}]=\frac{\boldsymbol{v}}
 {\sqrt{\max\!\left(N^{-1}\sum_{i=1}^{N}v_i^2,\varepsilon\right)}},
 \qquad \varepsilon=10^{-8}.
\end{equation}
The gate parameter $\eta$ is learned, with $\gamma$ initialized to $10^{-3}$.
There is no additional normalization after adding the two branches. The
coupling eigenbasis is fixed during training, whereas $f_{\theta}$ and $\eta$
are learned. The same $T_{\mathcal{H}}$ acts on encoder and prior spins.
Each $y_i$ is a continuous Hamiltonian-informed feature associated with spin
index $i$. The vector $\boldsymbol{y}$ is reshaped to the original
$16\times16\times16$ latent layout. A learned embedding matrix
$W_{\mathrm{emb}}\in\mathbb{R}^{16\times256}$ then produces generator
features at each spatial position:
\begin{equation}
 q_{b,d,h,w}=\sum_{c=1}^{16}y_{b,c,h,w}(W_{\mathrm{emb}})_{c,d}.
\end{equation}
Here $b$ indexes images in a batch, $c$ indexes latent channels, and $d$
indexes generator-feature channels. Thus the decoder receives
Hamiltonian-informed variables rather than bare spins, while retaining the
learned embedding layer before the convolutional generator.
\subsubsection{Convolutional generator}
The generator normalizes the embedded feature tensor and applies a $3\times3$
convolution from $256$ to $512$ channels. Its central bottleneck consists of
two residual blocks separated by spatial self-attention. Three resolution
levels then reverse the encoder pyramid: $16\times16$, $32\times32$, and
$64\times64$, with $512$, $256$, and $128$ channels. Each level contains two
residual blocks, with additional spatial attention at $16\times16$.
Upsampling uses nearest-neighbour interpolation by a factor of two followed
by a $3\times3$ convolution. A final normalization and $3\times3$ convolution
produce the image.
\subsection{Projected image discriminator}
Adversarial training uses a projected discriminator rather than a single
four-layer image classifier. Differentiable color, translation, and cutout
augmentations are applied to the images, which are then bilinearly resized
from $64\times64$ to $224\times224$ for the discriminator. A pretrained
EfficientNet-Lite0 backbone provides features at four scales. Channel
projections and cross-scale feature fusion form a frozen feature network
whose outputs have $64$, $64$, $128$, and $256$ channels, respectively.
Four separate discriminator heads are trained on these outputs. The frozen
feature network remains in evaluation mode, but gradients can still propagate
through it to generated images.

Each head uses spectrally normalized~\citep{miyato2018spectralnorm}
$4\times4$ convolutional downsampling,
batch normalization, and LeakyReLU activations with negative slope $0.2$.
The downsampling convolutions have stride two and padding one and the heads
progress to $512$ channels. A final spectrally normalized $4\times4$
convolution with stride one and no padding produces a spatial map of logits.
The maps from all four heads are then flattened and concatenated.
Training uses the hinge adversarial objective, with both reconstructions and
QPU-generated images included as fake inputs. These images are produced by the
shared decoder described above.

\newpage
\section{Nearest-neighbor comparison}
\label{sec:supp-knn}

As a qualitative check for model memorization, we compare QPU generated images
with their ten nearest neighbors from the full training dataset, ranked
by Euclidean distance in the Inception feature space used for FID.
Each row shows a generated image followed by its ten nearest training examples.

\begin{figure}[H]
    \centering
    \includegraphics[width=\linewidth]{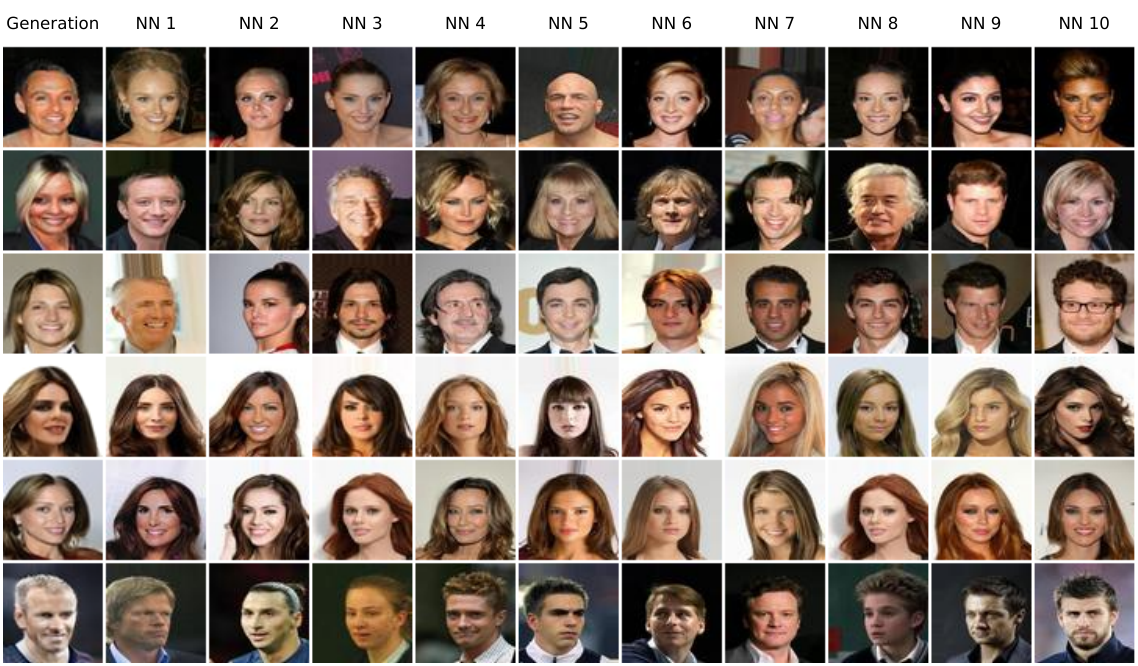}
    \caption{\textbf{CelebA64 nearest-neighbor comparison.}
    Generated images (left) and their ten nearest training images.}
    \label{fig:knn_celeba64}
\end{figure}

\clearpage

\begin{figure}[H]
    \centering
    \includegraphics[width=\linewidth]{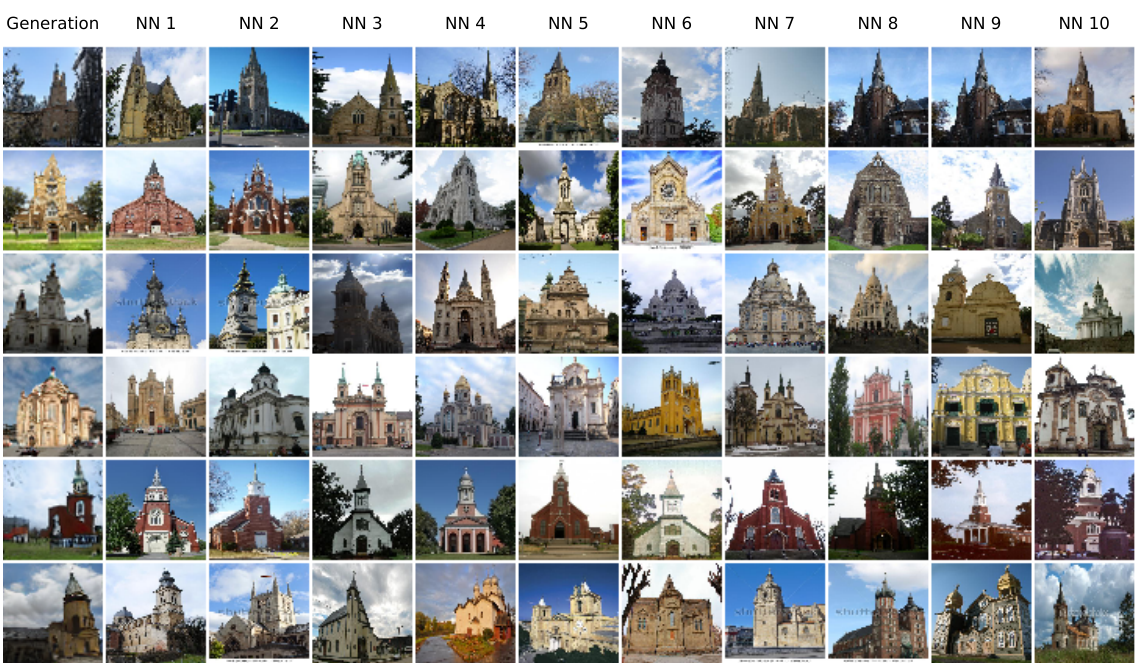}
    \caption{\textbf{Churches64 nearest-neighbor comparison.}
    Generated images (left) and their ten nearest training images.}
    \label{fig:knn_churches64}
\end{figure}

\begin{figure}[H]
    \centering
    \includegraphics[width=\linewidth]{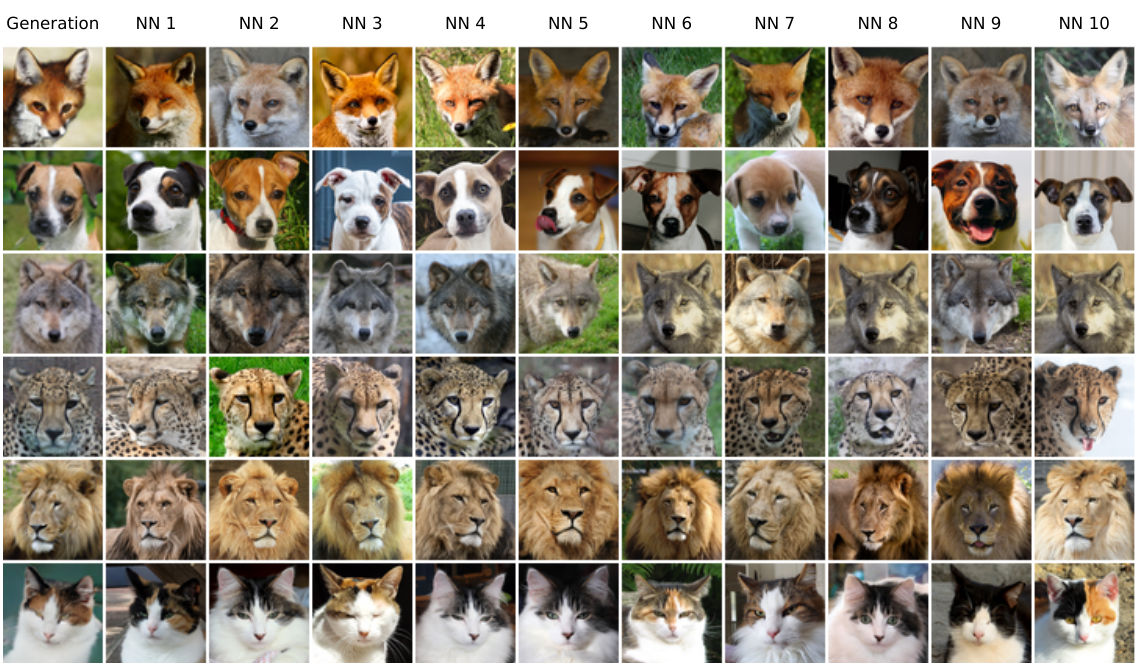}
    \caption{\textbf{AFHQ64 nearest-neighbor comparison.}
    Generated images (left) and their ten nearest training images.}
    \label{fig:knn_afhq64}
\end{figure}

\clearpage

\begin{figure}[H]
    \centering
    \includegraphics[width=\linewidth]{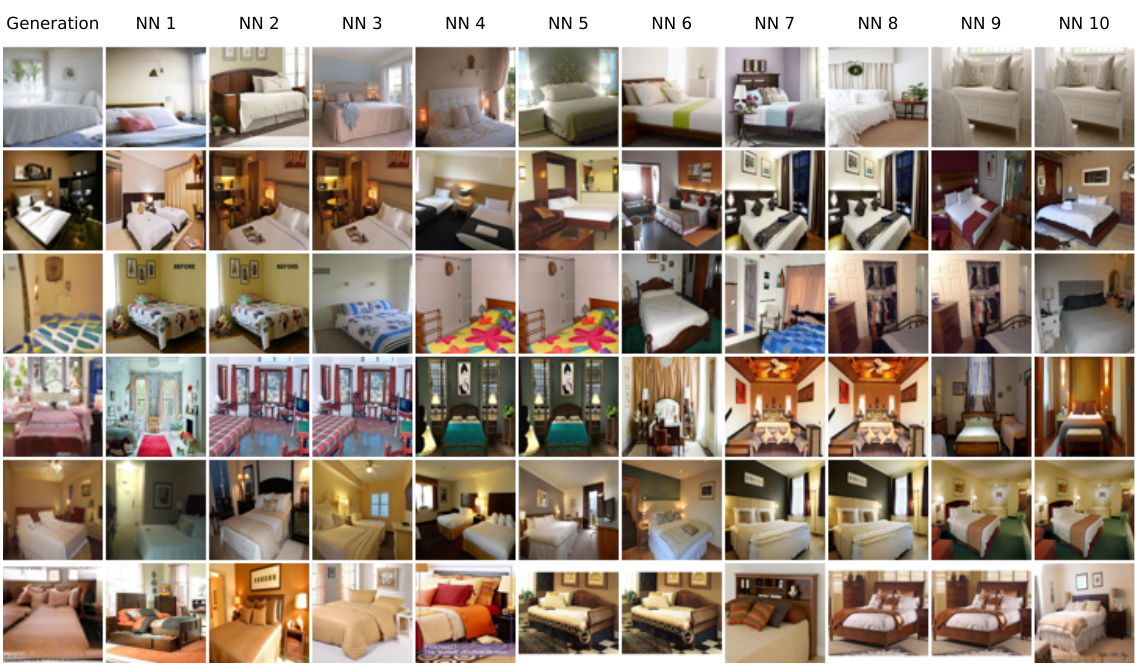}
    \caption{\textbf{Bedrooms64 nearest-neighbor comparison.}
    Generated images (left) and their ten nearest training images.}
    \label{fig:knn_bedrooms64}
\end{figure}

\begin{figure}[H]
    \centering
    \includegraphics[width=\linewidth]{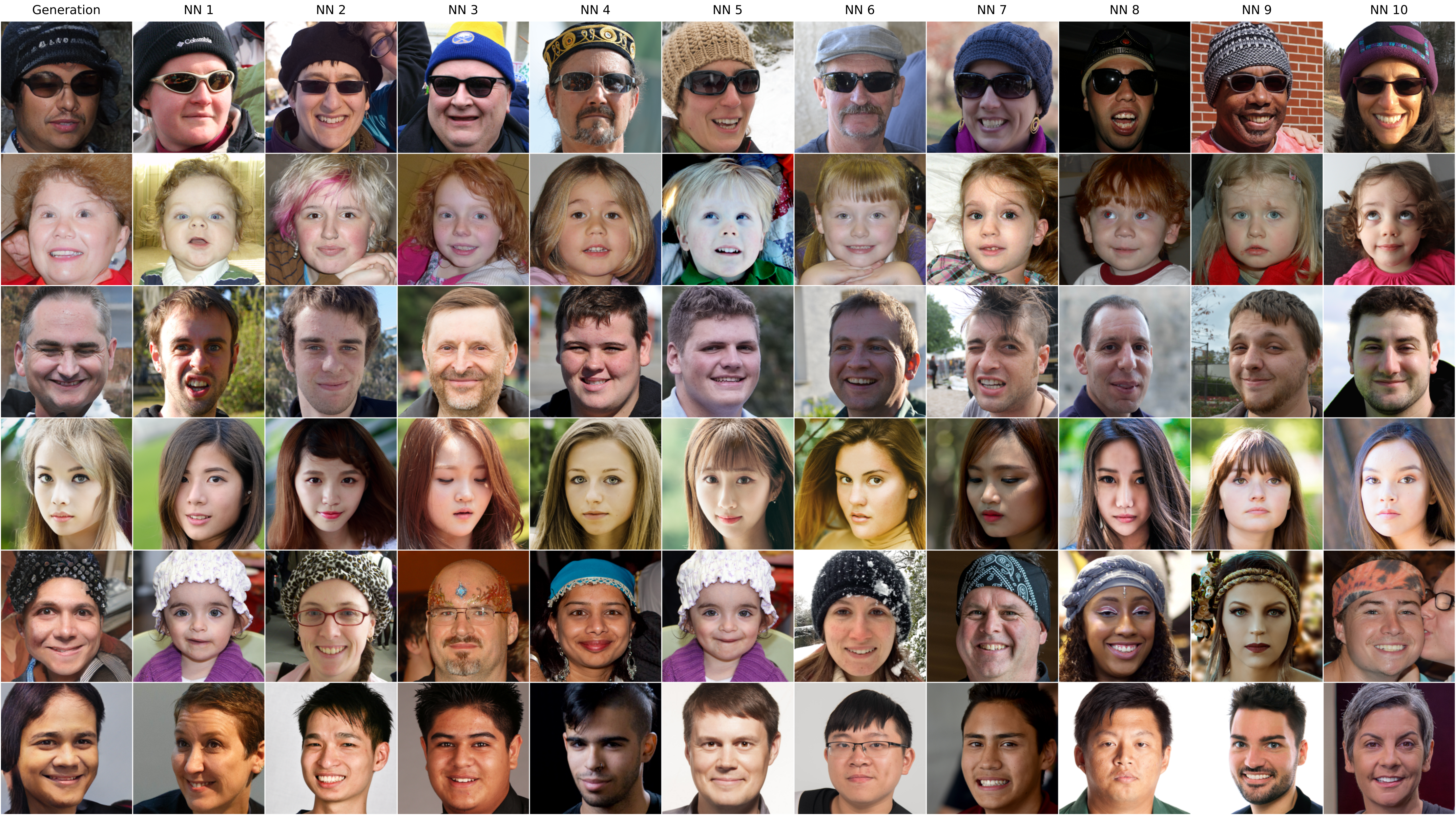}
    \caption{\textbf{FFHQ256 nearest-neighbor comparison.}
    Generated images (left) and their ten nearest training images.}
    \label{fig:knn_ffhq256}
\end{figure}

\clearpage

\section{QPU Prior Graph} \label{sec:supp-QPUpriorgraph}

\begin{figure}[h!]
    \centering
    \includegraphics[width=1\linewidth]{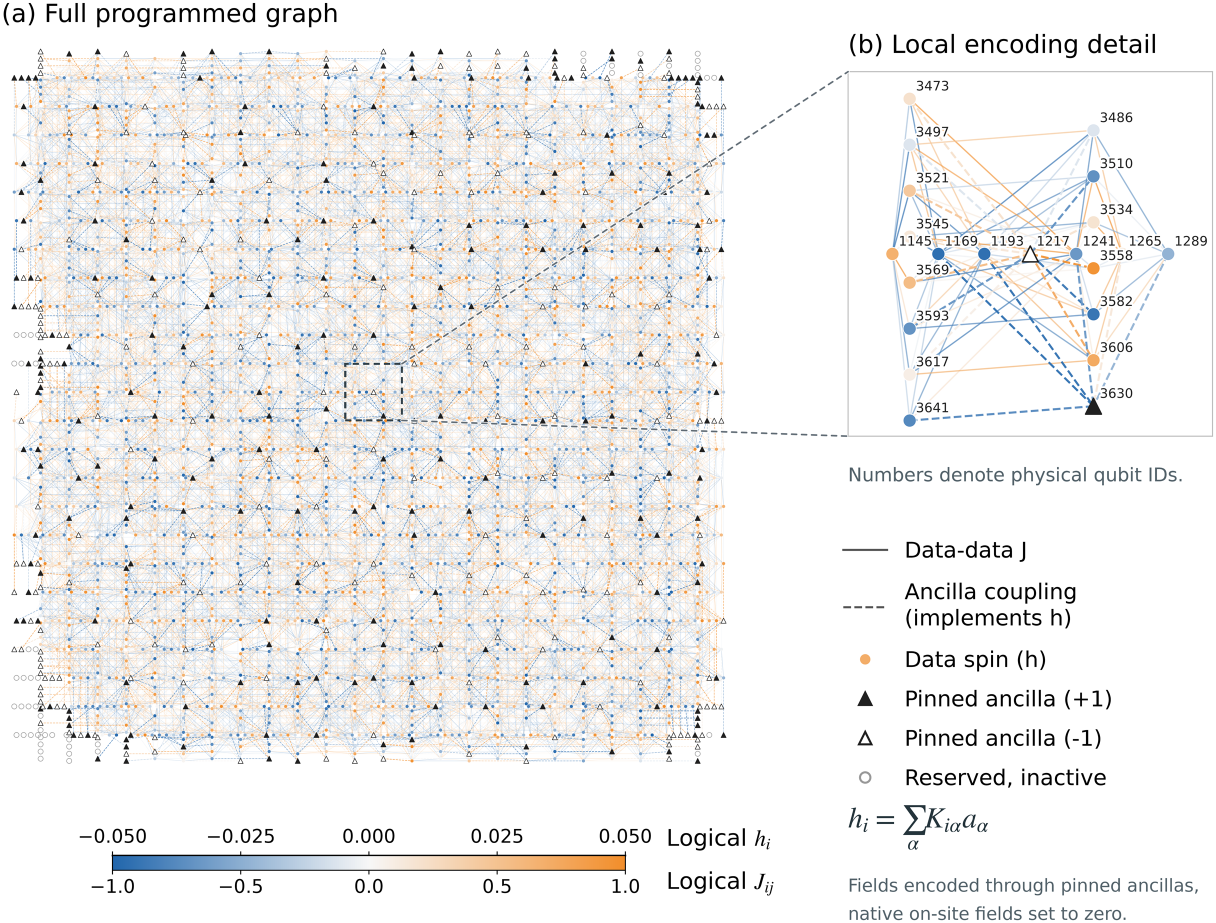}
    \caption{\textbf{Native Advantage2 QPU hardware connectivity and linear-ancilla encoding.}
\textbf{(a)} Programmed Ising instance on \texttt{Advantage2\_system5} QPU, composed of
$4096$ data qubits and $35{,}501$ data--data couplers. Effective longitudinal
fields are implemented through $4096$ additional couplers to $462$ shared,
flux-pinned ancillas, yielding $4558$ programmed qubits and $39{,}597$
couplers in total. Solid links are colored by the logical couplings
$J_{ij}$, and data qubits by their effective longitudinal fields $h_i$. Dashed links are
colored by the effective field contribution $K_{i\alpha}a_\alpha$, where
$K_{i\alpha}$ is the data--ancilla coupling and $a_\alpha$ the intended
pinned spin. Black and white triangles indicate $a_\alpha=+1$ and $-1$,
respectively and open gray circles denote $51$ reserved but unprogrammed
qubits. \textbf{(b)} Zoom--in of the boxed region in native hardware coordinates.
Labels identify physical qubits; only programmed couplers internal to the
zoomed-in region are shown. For ancillas fixed at their intended values,
$h_i=\sum_\alpha K_{i\alpha}a_\alpha$, while all native linear biases are
zero.}
    \label{fig:QPUpriorgraph}
\end{figure}

The correlated QPU prior is defined on $N=4096$ data spins
$\boldsymbol{s}\in\{-1,+1\}^{N}$.
The data spins occupy a connected subgraph of the working native Zephyr
topology of \texttt{Advantage2\_system5}. The classical energy associated with a spin configuration is described by Eq.~\eqref{eq:EP}.
The selected subgraph contains $35{,}501$ data--data couplers and reserves
$513$ qubits for field ancillas, of which $462$ are programmed in the instance. Ancillary spins are excluded from the
$4096$-component latent spin vector supplied to the generator.
The full native connectivity of the \texttt{Advantage2\_system5} QPU is shown in Fig.~\ref{fig:QPUpriorgraph}(a) with $J_{ij}$ drawn uniformly from $\{\pm \frac{1}{128}, \pm \frac{2}{128}, \ldots, \pm 1\}$ and $h_i$ uniformly from
$[-0.05,0.05]$ as shown by the colorbar at the bottom.

\subsection{Linear-ancilla field encoding}
\label{sec:EP}
The longitudinal fields $h_i$ in Eq.~\eqref{eq:EP} are implemented through
couplings $K_{i\alpha}$ between data qubits and neighboring ancilla qubits.
Individual ancilla qubits are shared with multiple data qubits. Flux-bias offsets
of magnitude $0.005\Phi_0$ align intended ancilla values
$a_\alpha\in\{-1,+1\}$, where $\Phi_0$ is the superconducting flux quantum.

Conditional on fixed ancilla signs, the longitudinal data-dependent
part of the programmed energy is
\begin{equation}
E_{\mathrm{LA}}(\mathbf{s}\mid\mathbf{a})
=\sum_{i,\alpha}K_{i\alpha}s_i a_\alpha
+\frac{1}{2}\sum_{i,j}J_{ij}s_i s_j,
\label{eq:supp-EP-LA}
\end{equation}
where $K_{i\alpha}=0$ for unprogrammed data--ancilla couplers.
The cross-sum counts each data--ancilla coupler once and therefore
requires no additional factor of $1/2$. Terms depending only on the
ancilla configuration are omitted. For the intended ancilla polarizations, $h_i=\sum_\alpha K_{i\alpha}a_\alpha, $
so that $E_{\mathrm{LA}}(\mathbf{s}\mid\mathbf{a})=E_P(\mathbf{s})$.
All native linear biases and direct data-qubit flux-bias offsets are zero. A local view of this
construction is shown in Fig.~\ref{fig:QPUpriorgraph}(b).

\section{Quantum Priors and Open-system Characterization} \label{sec:supp-lindbladsim}

\begin{figure*}[h]
\centering
\includegraphics[width=\textwidth]{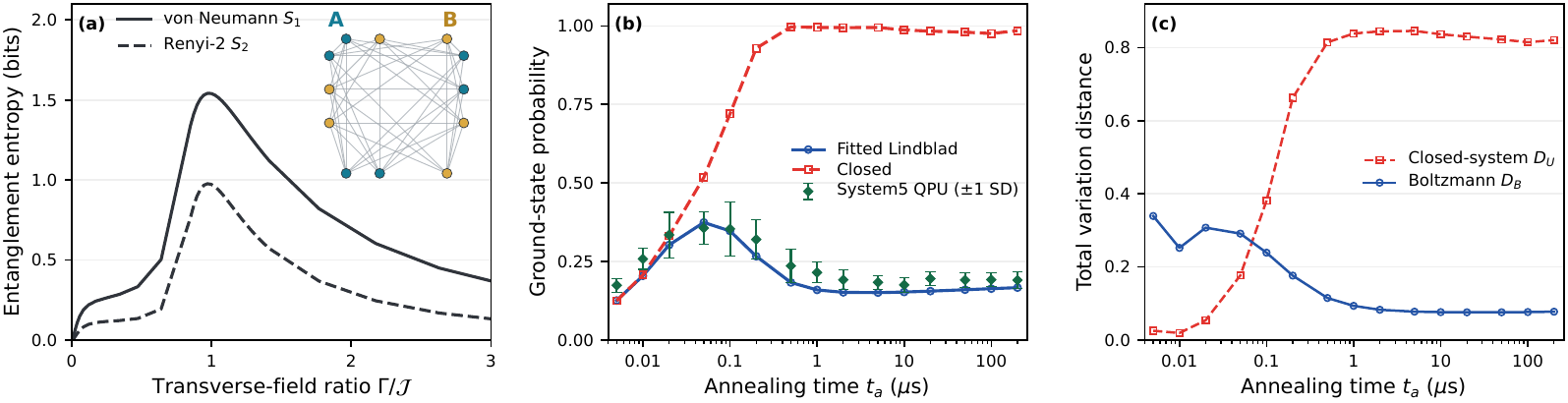}
\caption{\textbf{Lindblad simulation: Hamiltonian structure, experimental fit,
and prior-distribution characterization for the 12-qubit patch.}
\textbf{(a)} Instantaneous pure-ground-state entanglement entropies versus the transverse-field ratio $\Gamma/\mathcal{J}$: von Neumann entropy
$S_1=-\operatorname{Tr}(\rho_A\log_2\rho_A)$ (solid) and R\'enyi-2
entropy $S_2=-\log_2\operatorname{Tr}(\rho_A^2)$ (dashed), where
$\rho_A=\operatorname{Tr}_B
|g(\Gamma/\mathcal{J})\rangle\langle g(\Gamma/\mathcal{J})|$
for the fixed six/six qubit partition shown in the inset.
\textbf{(b)} Final Ising ground-state probability $P_0$ versus total hardware
annealing time $t_a$ for closed evolution, fitted Lindblad
model, and System5 QPU data ($16{,}000$ pooled reads per duration).
Error bars show $\pm1$ sample standard deviation of the ground-state probability estimates across 16 batches of 1000 QPU reads each.
\textbf{(c)} Total variation distance (TVD) over all $4096$ bitstrings between the
Lindblad output and the matching closed-system reference ($D_U$),
and between the Lindblad output and the numerically best-fit Boltzmann
reference ($D_B$). Only the scalar inverse temperature
$\beta_{\mathrm{eff}}\geq0$ is fitted separately at each duration,
with the programmed couplings $J_{ij}$ and fields $h_i$ held fixed.
Small $D_U$ indicates good agreement of output probabilities.
}
\label{fig:lindbladsim}
\end{figure*}

To explain the three dynamical regimes discussed in the main text in further detail, we simulate quantum annealing dynamics on a 12-qubit patch from the QPU prior graph shown in Fig.~\ref{fig:lindbladsim}(a). For this small system simulation, we calculate the ground-state entanglement and full output distribution. We also compare the closed-system evolution with a thermal Lindblad model fitted to samples from the QPU and study how the resulting prior changes with annealing time. 

\subsection{Lindblad simulation}
We use the main-text Hamiltonian $\mathcal{H}(u) = \Gamma(u)\mathcal{H}_D + \mathcal{J}(u)\mathcal{H}_P$ restricted to the 12-qubit patch, where $u=t/t_a$ is the normalized annealing time. The longitudinal fields $h_i$ follow the linear ancilla encoding described in the previous section.  We choose to model QPU dynamics with a time-dependent thermal Lindblad master equation based on a simplified version of the adiabatic Markovian framework of~\citet{Albash_2012}, neglecting the Lamb-shift Hamiltonian and using separate Lindblad channels for individual transitions between instantaneous energy eigenstates. Namely,
\begin{align}
    \frac{d\rho_{t_a}}{du}
    &= \eta t_a\left[ -\frac{i}{\hbar}[\mathcal{H}(u),\rho_{t_a}] + \mathcal{D}^{\mathrm{th}}_u[\rho_{t_a}] \right], 
    \label{eq:lindblad}
\end{align}
with initial state $\rho_{t_a}(0) = (\ket + \bra + )^{\otimes N}$, $N=12$ for different total hardware annealing times $t_a$. The dimensionless factor $\eta$ sets the effective simulation duration $t_{\mathrm{sim}}=\eta t_a$.
$\mathcal{D}^{\mathrm{th}}_u$ is a thermal Lindblad dissipator that models coupling of the system to a thermal bath:
\begin{align}
\mathcal{D}^{\mathrm{th}}_u[\rho]
&= \sum_{a\neq b} W_{ab}(u)\,
\mathcal{D}\!\left[\ket{a(u)}\!\bra{b(u)}\right]\rho  + \gamma(0)\sum_i
\mathcal{D}\!\left[Z_i^{\mathrm{diag}}(u)\right]\rho, 
\end{align}
where
\be
\mathcal{D}[L]\rho
= L\rho L^\dagger-\frac{1}{2}\{L^\dagger L,\rho\}.
\ee
Here $\ket{a(u)}$, and $E_a(u)$ are the instantaneous eigenstates and energies of $\mathcal{H}(u)$. The first term describes thermal transitions from $\ket{b(u)}$ to $\ket{a(u)}$ with rates $W_{ab}$. These transition rates depend on the Ohmic bath spectrum used and the matrix elements $|\langle a|Z_i|b\rangle|^2$ as used in the open-system D-Wave QPU modeling work from References \cite{Boixo2013, Mishra2018}.
For independent longitudinal baths with identical spectra, the
transition rates are
\be
W_{ab}(u)
=\gamma\!\left(\omega_{ba}(u)\right)
\sum_i\left|\langle a(u)|Z_i|b(u)\rangle\right|^2,
\qquad
\omega_{ba}(u)=\frac{E_b(u)-E_a(u)}{\hbar}.
\ee
$\gamma(\omega)$ is the thermal bath rate function, evaluated
at the angular frequency associated with the transition. Positive
$\omega$ corresponds to energy released to the bath.
We assume independent longitudinal Ohmic baths at $T=20 \,\mathrm{mK}$ with
\be
\gamma(\omega)= 2\pi\alpha\frac{\omega e^{-|\omega|/\omega_c}}{1-e^{-\omega/\theta}},
\qquad
\theta=\frac{k_{\mathrm B}T}{\hbar},
\qquad
\gamma(0)=2\pi\alpha\theta.
\ee
Here 
$\omega_c=8\pi\,\mathrm{ns}^{-1}$ corresponds to a $4$ GHz cutoff as used in Ref.~\citep{Albash_2012}.
For eigenstate pairs with nonzero rates, detailed balance gives
\be
\frac{W_{ab}(u)}{W_{ba}(u)}
=e^{-\beta[E_a(u)-E_b(u)]},\qquad \beta=(k_BT)^{-1}.
\label{eq:supp_detailed_balance}
\ee
The second term describes dephasing in the instantaneous energy basis through the diagonal components where $\gamma(0)$ is the zero-frequency bath rate and
\be
Z_i^{\mathrm{diag}}(u)
=\sum_a\langle a(u)|Z_i|a(u)\rangle\,|a(u)\rangle\langle a(u)|.
\ee
Both dissipative processes are governed by the same thermal Ohmic bath model, with detailed balance that suppresses upward energy transitions by a Boltzmann factor relative to the downward relaxations. Individual energy-level transitions are treated as separate Lindblad channels in this model description.

The final density operator at the end of the evolution gives the simulated computational-basis output distribution,
$p_{t_a}(\bm{z})=\langle\bm{z}|\rho_{t_a}(1)|\bm{z}\rangle$,
which we compare with QPU samples from the 12-qubit patch. We fit the bath strength $\alpha$ and effective timescale parameter $\eta$ jointly to QPU samples at all 15 annealing times used for full-scale model training in the results section of the main text. Minimizing the mean Kullback--Leibler divergence gives $(\alpha,\eta)=(0.0036,0.8839)$. Figure~\ref{fig:lindbladsim}(b) compares the fitted model with \texttt{Advantage2\_system5} QPU measurements and a closed-system calculation with $\alpha=0$. The plotted observable is the probability of sampling any classical ground state. Writing $E_P(z)=\langle z|\mathcal{H}_P|z\rangle$ and denoting the set of minimum-energy configurations on the 12-spin patch by $\mathcal G$, this probability is $P_0(t_a)=\sum_{z\in\mathcal G}p_{t_a}(z)$.
Each QPU point combines two acquisition rounds over eight spin-reversal gauges, with $1000$ reads per gauge per round, giving $16{,}000$ reads per duration. Error bars show $\pm1$ sample standard deviation of the 16 batch probabilities.
We numerically evolve the 12-qubit density matrix in the full $2^{12}=4096$-dimensional Hilbert space without truncation, using double precision and $4096$ time intervals, with the evolution generator fixed at each interval's midpoint.

\subsection{Ground-state entanglement}
The correlation capacity and spectral entropies in the main text characterize the classical Pearson correlation matrix estimated from QPU samples. Here we complement these measures by examining bipartite entanglement in the instantaneous ground state of the 12-spin Hamiltonian. These entanglement entropies provide a ground-state reference for understanding how the competition between the transverse field and Ising interactions can generate quantum correlations during annealing that shape the measured prior distribution. We use the fixed six/six partition $A|B$ shown in Fig.~\ref{fig:lindbladsim}(a). For the pure instantaneous ground
state $|g(u)\rangle$, the reduced density matrix is
$\rho_A(u)=\operatorname{Tr}_B|g(u)\rangle\langle g(u)|$.
We calculate its von Neumann and R\'enyi-2 entropies:
\be
S_1=-\operatorname{Tr}(\rho_A\log_2\rho_A),\qquad
S_2=-\log_2\operatorname{Tr}(\rho_A^2).
\label{eq:supp_ground_state_entropy}
\ee
Because the full ground state is pure, mixedness of $\rho_A$ arises entirely from entanglement between $A$ and $B$. The von Neumann entropy $S_1$ quantifies this bipartite entanglement, while the R\'enyi-2 entropy provides a complementary measure through the subsystem purity, $\operatorname{Tr}(\rho_A^2)=2^{-S_2}$. The quadratic weighting in the purity makes $S_2$ less sensitive to small eigenvalues than $S_1$. 
Both entropies vanish for product states and satisfy $0\leq S_2\leq S_1\leq6$ bits for the six/six partition. Because this instance has a unique classical ground state, both entropies vanish as the transverse field goes to zero. Both entropies reach their largest sampled values at $\Gamma/\mathcal J\simeq0.972$, with $S_1\simeq1.54$ bits and $S_2\simeq0.98$ bits.

\subsection{Comparison with Born and Boltzmann distributions}
To characterize the quantum dynamically generated prior distribution, we compare the Lindblad probabilities with the closed-system Born distribution $p^U_{t_a}(z)$ and with a fitted classical Boltzmann distribution $q_{\beta }(z)$ 
\be
p^U_{t_a}(z)=|\langle z|\psi_{t_a}(1)\rangle|^2, \qquad
q_{\beta }(z) =\frac{e^{-\beta E_P(z)}}{\sum_{z'}e^{-\beta E_P(z')}}.
\label{eq:supp_boltzmann_reference}
\ee
We consider the total variation distance and define the distributional distances for the Lindblad output distribution versus the Born distribution $D_U(t_a)$ and Boltzmann distribution $D_B(t_a)$ at $15$ different total anneal durations
\be
\mathrm{TV}(p,q)=\frac12\sum_z|p(z)-q(z)|,\qquad
D_U(t_a)=\mathrm{TV}(p_{t_a},p^U_{t_a}), \qquad
D_B(t_a)=\mathrm{TV}\bigl(p_{t_a},q_{\beta (t_a)}\bigr),
\label{eq:supp_tvd_unitary}
\ee
evaluated from the simulated probabilities over all $2^{12}=4096$ bitstrings. At each annealing duration, the effective inverse-temperature $\beta \geq 0$ is fitted to minimize the total variation distance (TVD) while keeping the defined $J$ and $h$ fixed. For the short anneal durations, approximately $5$--$20\,ns$, Fig.~\ref{fig:lindbladsim}(c) shows close agreement with the closed-system output, $D_U\simeq0.02$--$0.06$, and a larger distance from the fitted Boltzmann distribution, $D_B\simeq0.25$--$0.34$. As the anneal becomes slower, $D_U$ increases and $D_B$ decreases. At a certain annealing time ($\sim 100 \,n$s) $D_U$ and $D_B$ cross, and for long anneal durations, both distances approach approximately $0.82$ and $0.08$, respectively. A single effective inverse-temperature therefore provides an approximate description of the long-time output distribution with the programmed couplings and fields held fixed.
\subsection{Interpretation of the three QPU dynamical regimes}
Following Amin's characterization of three QPU dynamical regimes~\citep{searching2015amin}, we will provide some brief insight into the sampling distributions of the Lindblad simulation for the 12-qubit QPU patch from each regime, and interpret the regimes through the competition between coherent driving and thermal environment interaction. 

At short anneal durations ($t_a \lesssim 20\,ns$), when the accumulated environmental effects are negligible: $\eta t_a\int_0^1\Gamma_{\mathrm{env}}(u)du \ll 1$, where $\Gamma_{\mathrm{env}}$ is a characteristic rate of relaxation and dephasing, and the evolution is approximately unitary and in the coherent regime. For a pure initial state and negligible bath action, the master equation reduces to Schr\"{o}dinger's evolution where
\begin{equation}
    \rho_{t_a}(1) \simeq \ket{\psi_{t_a}(1)}\bra{\psi_{t_a}(1)}, \qquad p_{t_a}(\bm z) \simeq \left| \langle \bm{z} | \psi_{t_a}(1) \rangle \right|^2.
    \label{eq:coherentregime}
\end{equation}
In the sudden quench limit when $t_a \to 0$, the prior becomes $p_{t_a}(\bm{z}) \to 2^{-N}$: effectively a factorized uniform Bernoulli distribution from measuring the initial product $\ket{+}^{\otimes N}$ state in the computational basis. The small short time $D_U$ shows agreement with closed-system sampling, with the prior effectively acting as a Born distribution.

At intermediate anneal durations, the system is in the decohering regime where environmental effects become non-negligible but the relaxation term is too slow to maintain instantaneous equilibrium ($\tau_{\mathrm{rel}} \gtrsim \tau_{\mathrm{drive}}$).
Here $\tau_{\mathrm{rel}}$ is the relevant relaxation time and $\tau_{\mathrm{drive}}$ is the timescale over which the Hamiltonian and its equilibrium populations change. Thermal transitions redistribute populations, while dephasing
suppresses coherences in the instantaneous energy basis.
Dephasing alone does not establish thermal populations. In the 12-qubit patch, this competition is seen as a decrease in ground-state probability and an increasing distance from the closed-system output from approximately $50\,ns$--$1\,\mu s$. In the decohering regime, environment transitions reshape the output distribution, which depends on annealing duration and differs from both the closed-system and fitted Boltzmann reference distributions. 

At long anneal durations ($t_a \gtrsim 1\,\mu s$), the evolution is quasistatic, where $\tau_{\mathrm{rel}} \ll \tau_{\mathrm{drive}}$ for most of the anneal and relaxation enables approximate following of instantaneous thermal equilibrium. As the transverse field term decreases, the transition matrix elements can become small and the populations can freeze. If this occurs over a narrow interval near $u_*$, the populations are approximately
Boltzmann weights at that point~\citep{searching2015amin}. Assuming negligible coherences and subsequent transitions between instantaneous eigenstates, the final distribution is 
\be
p_{t_a}(z)\simeq
\sum_a\frac{e^{-\beta E_a(u_*)}}{Z(u_*)}
|\langle z|a(1)\rangle|^2,
\qquad Z(u_*)=\sum_a e^{-\beta E_a(u_*)}.
\label{eq:supp_freezeout_prior}
\ee
The frozen eigenstate populations therefore determine the readout through their overlaps with the computational basis. When the transverse field is already negligible at freeze-out, the Hamiltonian is approximately proportional to $\mathcal{H}_P$, giving the classical Boltzmann $p_{t_a}(z)\propto e^{-\beta E_P(z)}$. Residual transverse fields at freeze-out or different populations freezing at different times during the anneal can produce deviations from this single-temperature Boltzmann description. The simulated small nonzero long anneal time $D_B$ is consistent with an approximate Boltzmann description.

These simulation results illustrate how quantum evolution and thermal relaxation shape the QPU prior. The crossover ranges and Kibble--Zurek interpretation for the $4096$-spin system remain based on the energy and temperature response
measured in the main text and the large-system studies discussed in Ref.~\cite{king2023quantumcritical}, the small patch simulation does not independently establish
that scaling.
\end{document}